\documentclass[%
 reprint,
 amsmath,amssymb,
 aps,
 prb,
floatfix,
]{revtex4-2}
\usepackage{graphicx}
\usepackage{tabularx}
\usepackage{dcolumn}
\usepackage{bm}
\usepackage[hidelinks]{hyperref}
\usepackage{color}
\usepackage{physics}
\usepackage{dsfont}
\usepackage{pgf,tikz}
\usepackage{pgfplots}
\pgfplotsset{compat=1.18}
\usepackage{adjustbox}
\usepackage{soul}
\usepackage{amsmath,amssymb,physics}
\usepackage{rotating} 
\usepackage{comment}
\allowdisplaybreaks[3]

\hypersetup{citecolor=red,colorlinks=true,urlcolor=blue}

\usepackage{lmodern}
\usepackage[T1]{fontenc}

\newcommand{\IOPPAS}{Institute of Physics PAS, Aleja Lotnik\'ow 32/46, 02-668 Warszawa, Poland}

\begin{document}

\title{
Optical two-axis counter-twisting in spinor Bose-Einstein condensates
}

\author{Navid Kazemiseresht, Jakub Grabarczyk, Emilia Witkowska}
\affiliation{\IOPPAS}
\email{ewitk@ifpan.edu.pl}

\begin{abstract}
Two-axis counter-twisting squeezes spins exponentially fast and more deeply than one-axis twisting, yet it has remained hard to realize since both models were proposed over thirty years ago. 
We show that two weak off-resonant beams with orthogonal linear polarizations realize it in spin-$f$ condensates, where the tensor light shift projected onto the maximal-spin manifold acts as collective twisting with optically controlled axis, sign, and rate. A Holstein-Primakoff analysis yields closed-form limits set by collective noise and an optimal atom number.
\end{abstract}

\date{\today}

\maketitle

\emph{Introduction-- }
Spin squeezing is the most practical entanglement resource for surpassing the standard quantum limit in atomic sensors~\cite{pezze2018}. 
There are two archetypal models considered for their dynamical generation from an initial spin coherent state, namely one-axis twisting (OAT) and two-axis counter-twisting (TACT)~\cite{kitagawa1993}. 
Squeezing due to OAT is widely implemented in atomic vapors~\cite{Bao_2020} and Bose-Einstein condensates (BECs) \cite{Est_ve_2008,Gross_2010,Riedel_2010}, cavity systems~\cite{PhysRevLett.104.073602,Braverman_2019,Pedrozo_Pe_afiel_2020}, Rydberg arrays~\cite{Bornet_2023,Eckner_2023}, and trapped ions~\cite{Bohnet_2016,Franke_2023}, but it scales only as $J^{-2/3}$ with the total spin $J$~\cite{kitagawa1993,muessel2014}. 
TACT squeezes exponentially fast along a fixed direction and reaches the Heisenberg scaling $\xi^2\propto J^{-1}$~\cite{kitagawa1993,kajtoch2015,munoz2023}.

TACT requires simultaneous twisting of opposite sign about orthogonal axes, which natural interactions rarely provide. 
Proposals therefore average OAT into TACT by pulse sequences or driving~\cite{Liu_2011,Huang_2015}, or engineer atom-photon and cavity-mediated couplings~\cite{PhysRevLett.118.083604,Wang_2017,Borregaard_2017,Reilly_2024}. Only recently have TACT-type Hamiltonians been realized in polar molecules, optical cavities, and solid-state spin ensembles~\cite{Miller_2024,luo2024hamiltonianengineeringcollectivexyz,Gao2025SignalAmplification}. 
In BECs, the workhorse of atomic squeezing experiments, collisions provide OAT with a fixed axis~\cite{Est_ve_2008,Gross_2010,Riedel_2010}, and spin-mixing provides squeezing in the spin-nematic sector~\cite{Hamley2012,Mao2023}. 
TACT of the collective spin has remained out of reach in the BEC platform.

Here we show that spin-$f$ BECs with $f\ge 1$~\cite{kawaguchi2012, stamperkurn2013} contain all the ingredients for TACT, with the twisting supplied by light. 
Spin-dependent collisions open an energy gap around the maximal-spin manifold, which contains every coherent spin state. 
Within it, the tensor AC Stark shift of a weak off-resonant beam~\cite{deutsch2010,Moshiri_2026,burba2024} becomes a twisting Hamiltonian whose axis, sign, and rate are controlled by the polarization, detuning, and intensity. Two beams with orthogonal polarizations and opposite light shifts therefore produce TACT continuously, without pulse sequences or cavities.
We show that optical TACT reaches $\xi^2_{\rm best}\propto(fN)^{-1}$ for $N$ atoms of spin $f$, at a rate $(2f-1)$ times the light shift, so that large-spin atoms squeeze faster and deeper.
We also identify the limits imposed by the collisional gap and by collective technical noise, which either weakens the scaling of squeezing or sets an optimal atom number.

The protection of squeezing by an energy gap was proposed for interacting spin-1/2 systems in optical lattices~\cite{Rey2008,Perlin2020,PhysRevB.108.104301,PhysRevB.109.214310,Duha2026} and extended to multi-level and high-spin atoms~\cite{Bahamnia2026,Dunikowski2026squeezing,Dunikowski2026eigen}. TACT protected by Heisenberg exchange was also proposed~\cite{PhysRevLett.129.090403,Koyluoglu2025}. In these schemes, however, the interactions provide both the energy gap and the twisting, which then have to be engineered from the interaction structure. 
In our work, the roles of the two ingredients are separated. The spin-dependent collisions provide only the energy gap, while the twisting is supplied entirely by light. The axis, sign, and strength of the twisting are thus under full optical control, giving access to OAT, TACT, and their time-reversed counterparts in the same setup, for any spinor BEC from alkali to lanthanide atoms~\cite{giovanoudis2026}.

\emph{Gap-protected collective twisting-- }
We consider $N$ bosonic atoms of spin $f$ in a tight trap, where all spin components share one spatial mode $\phi(\mathbf r)$, so the system can be described within the single-mode approximation (SMA)~\cite{PhysRevA.102.023324}.
Due to the symmetry, two colliding bosons of spin~$f$ can only interact through channels with their total spin being even $\mathcal{F} \in \{0, 2, \dots, 2f\}$~\cite{kawaguchi2012}.  
By integrating over the spatial degrees of freedom, one ends up with the following spin-$f$ Hamiltonian~\cite{kawaguchi2012}:
\begin{equation}
\hat{H}_{\text{SMA}} =  \frac{1}{2} \sum_{\mathcal{F}=0,2,\dots}^{2f} c_\mathcal{F} \sum_{\mathcal{M}=-\mathcal{F}}^{\mathcal{F}} \hat{\mathcal{A}}_{\mathcal{F},\mathcal{M}}^\dagger \hat{\mathcal{A}}_{\mathcal{F},\mathcal{M}},
\label{eq:HSMA}
\end{equation}
where $\hat{\mathcal{A}}_{\mathcal{F},\mathcal{M}} = \sum_{m,m'} \langle \mathcal{F}, \mathcal{M} | f, m; f, m' \rangle \hat{a}_{m} \hat{a}_{m'}$ annihilates a pair with total spin $\mathcal F$, $\hat a_m$ annihilates an atom in the sublevel $m$, and $c_\mathcal{F}=g_\mathcal{F}\int d\mathbf r\,|\phi|^4$. 
For $f=1,2,3$,~\eqref{eq:HSMA} is commonly rewritten as $\hat H_{\rm SMA}=\tfrac{c_1}{2}\hat{J}^2+\hat H'$, where $\hat H'$ contains spin-independent terms~\cite{kawaguchi2012}. $\hat{J}^2= \hat{J}^2_x+ \hat{J}^2_y + \hat{J}^2_z $ and $\hat{J}_{x} \pm i \hat{J}_{y}=\hat J_\pm$, with $\hat J_+=
\sum_{m_f=-f}^{f-1}\alpha_{f,m_f} \, \hat a^\dagger_{ m_f+1}\hat a_{ m_f} $ and $\alpha_{f,m_f} = \sqrt{(f-m_f)(f+m_f+1)}$, while $\hat{J}_{z} = \sum_{m_f=-f}^{f}m_f  \, \hat{a}^\dagger_{ m_f}\hat a_{ m_f}$. 
The coefficient of $\hat{J}^2$ sets the natural energy scale, and we use $c\equiv|c_1|N$ as the unit of energy and $1/c$ as the unit of time with $\hbar=1$ throughout this work. 

Being rotationally invariant, $\hat H_{\rm SMA}$ conserves the collective spin, so its eigenstates form multiplets of fixed $J$. 
Consequently, spin states $|J, M\rangle$, being eigenstates of the $\hat{J}^2$ and $\hat{J}_z$ operators with corresponding eigenvalues $J(J+1)$ and $M$, are eigenstates of $\hat{H}_{\text{SMA}}$ with energy $E_J$, $\hat{H}_{\text{SMA}}|J,M\rangle = E_J |J,M\rangle$. 
The fully polarized state $|J,J\rangle=|N,0,\dots,0\rangle$, where $J=fN$, and all coherent spin states $|\theta,\varphi\rangle=e^{-i\hat J_z\varphi}e^{-i\hat J_y\theta}|J,J\rangle$ lie in the maximal-spin Dicke manifold  $J=fN$. The nearest manifold reachable by a rank-2 perturbation is $J=fN-2$, separated by the energy gap $\Delta E=|E_{fN}-E_{fN-2}|=|c_1|(2fN-1)\simeq 2fc$, see Supplemental Material (SM)~\cite{SM} for derivation.

A linearly polarized off-resonant beam with polarization $\mathbf e$ shifts each atom by $q_{\rm opt}(\mathbf f\cdot\mathbf e)^2$, with $q_{\rm opt}$ proportional to the intensity and the tensor polarizability and $\mathbf {f} $ single-atom spin~\cite{lekien2013,deutsch2010,burba2024}. The scalar shift is constant and the vector shift vanishes~\cite{burba2024}. 
For $|q_{\rm opt}|\ll\Delta E$, the many-body light shift $\hat V_{\mathbf e}=q_{\rm opt}\sum_{m,m'}\hat a^\dagger_m[(\mathbf f\cdot\mathbf e)^2]_{mm'}\hat a_{m'}$ can be treated as a perturbation and acts, to leading order in $q_{\rm opt}/\Delta E$, through its projection $\hat P=\sum_M|J,M\rangle\langle J,M|$ onto the maximal-spin manifold defining the effective model $\hat H^{(0)} = \hat P\hat V_{\mathbf e}\hat P$~\cite{BRAVYI20112793}.

Up to a constant, $\hat V_{\mathbf e}$ is a sum of single-atom rank-2 tensors, so by the Wigner-Eckart theorem its projection is proportional to the collective tensor $(\hat{\mathbf J}\cdot\mathbf e)^2-J(J+1)/3$ leading to 
\begin{equation}
\hat H^{(0)}=\chi_{\rm opt}\,(\hat{\mathbf J}\cdot\mathbf e)^2,\qquad
\chi_{\rm opt}=q_{\rm opt}\,\frac{2f-1}{2J-1},
\label{eq:heff-st-dick}
\end{equation}
with $J=fN $ and up to a constant, see SM~\cite {SM} for derivation. 
Within the protected manifold, light acts as a twisting model with axis $\mathbf e$ and with sign and strength set by $q_{\rm opt}$, so by the detuning and intensity. 
Reversing the sign of the light shift enables the time-reversed dynamics, which is useful for interaction-based readout~\cite{Davis2017, Haine_2018, Niezgoda_2019}. 

A single beam yields OAT, as found for $f=1$ in Ref.~\cite{giovanoudis2026}. Our derivation reveals, however, that the mapping of spinor BECs onto the OAT model is a generic consequence of a weak tensor light shift projected on the maximal-spin manifold, establishing a general framework for optically engineering twisting in spin-$f$ BECs.


Interactions enter only through $\Delta E$, to leading order in $q_{\rm opt}/\Delta E$, which bounds the light shift and hence the twisting time.
This is relevant to strongly magnetic atoms, e.g. Cr ($f=3$) and Dy ($f=8$), where dipole-dipole interactions are not negligible~\cite{kawaguchi2012}.
Within the SMA and for a spherical trap, the anisotropic dipolar term averages out, leaving the maximal spin manifold and its gap intact~\cite{PhysRevA.93.023627}, while anisotropic traps add a collective twisting term that can assist the optical one~\cite{PhysRevA.93.023627}.
However, the SMA neglects dipolar relaxation, which transfers spin to orbital angular momentum and must remain slow on the squeezing time scale. 
It was recently suppressed in a two-component $^{162}$Dy spin mixture at a suitable magnetic field~\cite{Lecomte2025}. 
Tensor light shifts have already been used to prepare nonclassical states of individual $f=8$ spins of Dy atoms~\cite{Chalopin2018}.

\begin{figure}[]
  \centering
  \includegraphics[width=\columnwidth]{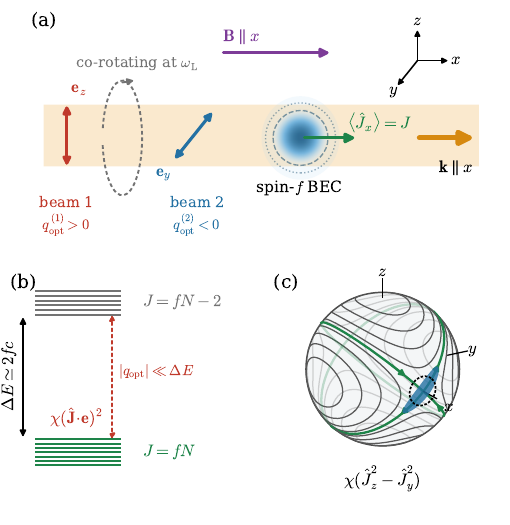}
  \caption{Optical TACT in a spinor BEC. (a) Two mutually incoherent beams with orthogonal linear polarizations and opposite tensor light shifts act on the BEC. The bias field is along the mean spin. (b) Spin-dependent collisions isolate the maximal-spin manifold $J=fN$ by the gap $\Delta E\simeq2fc$; for $|q_{\rm opt}|\ll\Delta E$ the light acts only within this manifold. (c) Mean-field flow of $\chi(\hat J_z^2-\hat J_y^2)$ on the Bloch sphere: an initial coherent state at the saddle point on the $x$ axis (dotted circle) is squeezed exponentially fast along a diagonal of the $y$-$z$ plane (red ellipse).}
  \label{fig:scheme}
\end{figure}

\begin{figure}[]
    \centering
    \includegraphics[width=\linewidth]{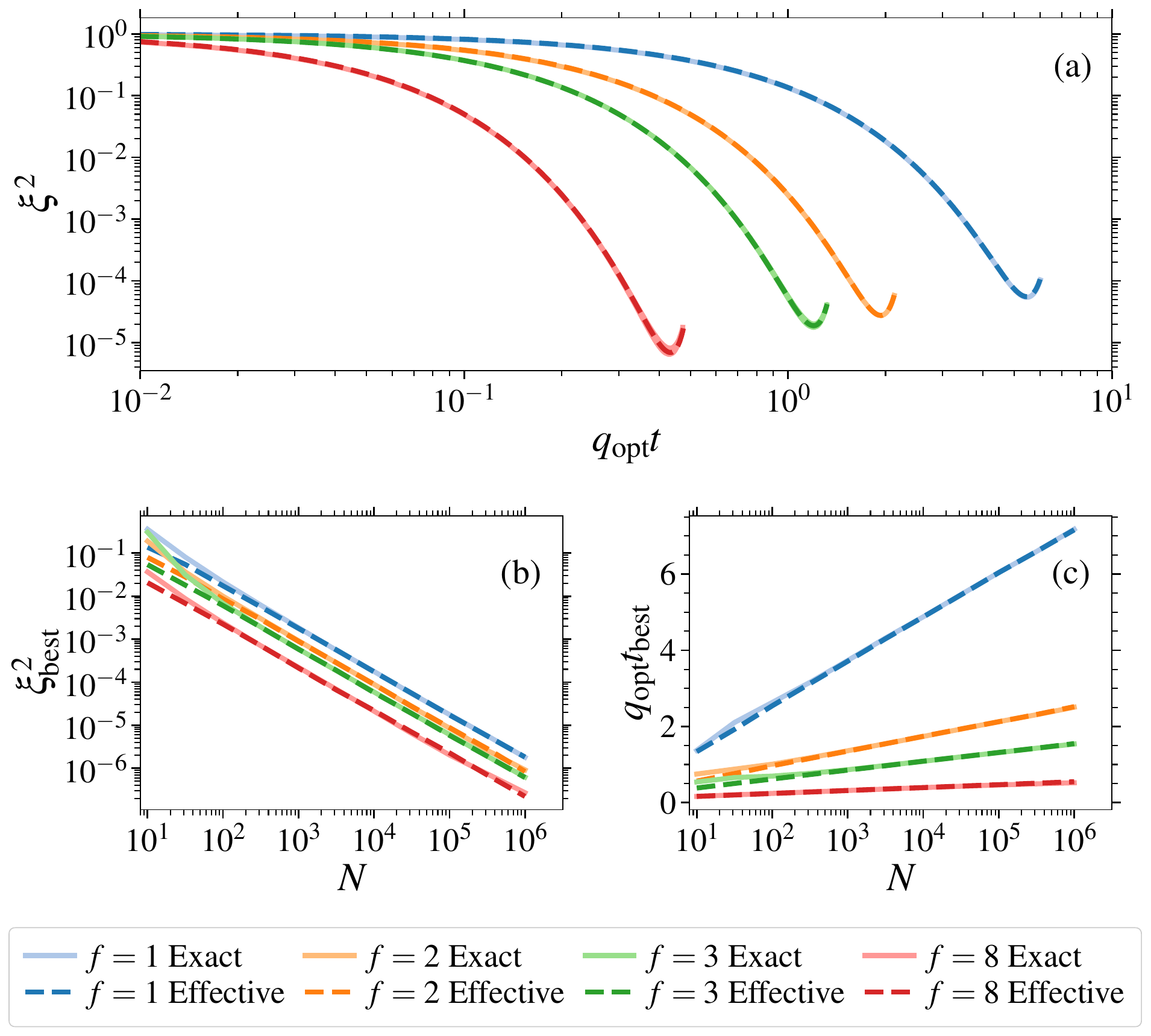}
    \caption{(a) Spin squeezing parameter versus time for $f=1,2,3,8$ (blue, orange, green, red) from dTWA simulations of $\hat H_{\rm Exact}$ (solid) and of the effective TACT Hamiltonian~\eqref{eq:heff-st-dick-TACT} (dashed), for $N=31622$ and $q^{(1)}_{\rm opt}=-q^{(2)}_{\rm opt}=10^{-4}c$. 
    For numerical simulations of $\hat H_{\rm Exact}$, we used the scattering lengths reported in~\cite{kawaguchi2012}, see~\cite{SM} for details.
    (b) Best squeezing and (c) the best squeezing time versus $N$, consistent with $N \xi^2_{\rm best} \propto f^{-1}$ and $q_{\rm opt} t_{\rm best} \propto \ln(f N)/[2(2f-1)]$ characteristic to the TACT dynamics.
    }
    \label{fig:fig2}
\end{figure}

\emph{Two-axis counter-twisting--}
We now apply two mutually incoherent beams: beam~1 polarized along $z$ with light shift $q^{(1)}_{\rm opt}$, and beam~2 polarized along $y$ with light shift $q^{(2)}_{\rm opt}$ as illustrated in Fig.~\ref{fig:scheme}(a). Their tensor shifts add, 
$\hat H_{\rm ACT}^{(2)}= \sum_{m'_f, m_f} \hat{a}_{m'_f}^\dagger \left[ q^{(1)}_{\rm opt}(f_z^2)_{m'_f, m_f}  + q^{(2)}_{\rm opt}(f_y^2)_{m'_f, m_f}  \right]\hat{a}_{m_f}$,
with $f_\sigma$ being the spin-$f$ matrix along the $\sigma$ axis~\cite{burba2024}
and since the projection is linear,
\begin{equation}
\hat H^{(0)}_{\rm TACT}=\chi^{(1)}_{\rm opt} \hat J_z^2 + \chi^{(2)}_{\rm opt}\hat J_y^2,
\qquad \chi^{(1,2)}_{\rm opt}=q^{(1,2)}_{\rm opt}\frac{2f-1}{2J-1}.
\label{eq:heff-st-dick-TACT}
\end{equation}
For $q_{\rm opt}\equiv q^{(1)}_{\rm opt}=-q^{(2)}_{\rm opt}$ and $\chi\equiv\chi^{(1)}_{\rm opt}=-\chi^{(2)}_{\rm opt}$ we obtain the TACT Hamiltonian $\hat H^{(0)}_{\rm TACT} = \chi(\hat J_z^2-\hat J_y^2)$, which works for $|q_{\rm opt}|\ll \Delta E$ and has a saddle point located at the $x$ axis~\cite{kajtoch2015}, as illustrated in Fig.~\ref{fig:scheme}.

A bias field adds a Zeeman term that does not commute with~\eqref{eq:heff-st-dick-TACT} and would change the effective TACT model.
We therefore align the field with the $x $ axis along the mean spin and let the beam polarizations co-rotate about $x$, so that the projected Hamiltonian~\eqref{eq:heff-st-dick-TACT} holds exactly in the rotating frame as illustrated in Fig.~\ref{fig:scheme}(a). 
The quadratic Zeeman shift only renormalizes $\chi^{(1,2)}_{\rm opt}$ and can be compensated by the beam balance~\cite{SM}. 
Residual fluctuations of the field or of the rotation frequency give channel B, discussed later.

Starting from the spin coherent state at the saddle, fluctuations along the diagonals of the $y$-$z$ plane are squeezed and anti-squeezed. The scaling of squeezing with $J$ can be captured by using the Holstein-Primakoff (HP) expansion around the saddle:
$\hat J_x=J-\hat a^\dagger\hat a$, 
$\hat J_y\simeq\sqrt J\,\hat x$, 
$\hat J_z \simeq\sqrt J \hat p$ with bosonic operators $\hat a = (\hat x + i \hat p)/\sqrt{2}$ and $\hat a^\dagger = (\hat x - i \hat p)/\sqrt{2}$. 
The analytical expression  
$\xi^2=e^{-4 \chi J t} \left[ 1- \sinh^2 (2 J \chi t)/J \right]^{-2}$ 
is valid as long as the relative depletion $\eta = \langle\hat a^\dagger\hat a\rangle(t_\eta)/J$ remains small, see SM for benchmark. 
At close to the best squeezing time $\chi t_\eta\simeq\ln(4\eta J)/(4J)$ we have $\xi^2_\eta\simeq[4\eta J(1-\eta)^2]^{-1}$, which is the smallest for $\eta=1/3$ and has the TACT scaling~\cite{kitagawa1993,kajtoch2015,SM}. 

Fig.~\ref{fig:fig2} confirms these predictions for spin $f=1,2,3,8$ BECs. The simulations use the discrete truncated Wigner approximation (dTWA)~\cite{Schachenmayer_2015} implemented for both the exact $\hat H_{\rm Exact} = \hat H_{\rm SMA} + \hat H^{(2)}_{\rm ACT}$ and effective $\hat H^{(0)}_{\rm TACT}$ Hamiltonians with the two beams balanced, and benchmarked against exact numerical results in~\cite{SM}. 
The exact and TACT dynamics agree and follow $\xi^2 _{\rm best}\propto (fN)^{-1}$ and $q_{\rm opt} t_{\rm best} \simeq \ln (f N)/(2 (2f-1))$. 
They show that the best squeezing decreases as $f N$ while the best squeezing time grows logarithmically with $N$ and decreases as $2f-1$.
At fixed $q_{\rm opt}$ and $N$, an $f=8$ BEC achieves squeezing $12.5$ times faster and $8$ times deeper than an $f=1$ BEC.
The SMA requires tightly confined condensates, and our dTWA results for large $N$ should be understood within this approximation.

\begin{figure}[]
    \centering
    \includegraphics[width=\columnwidth]{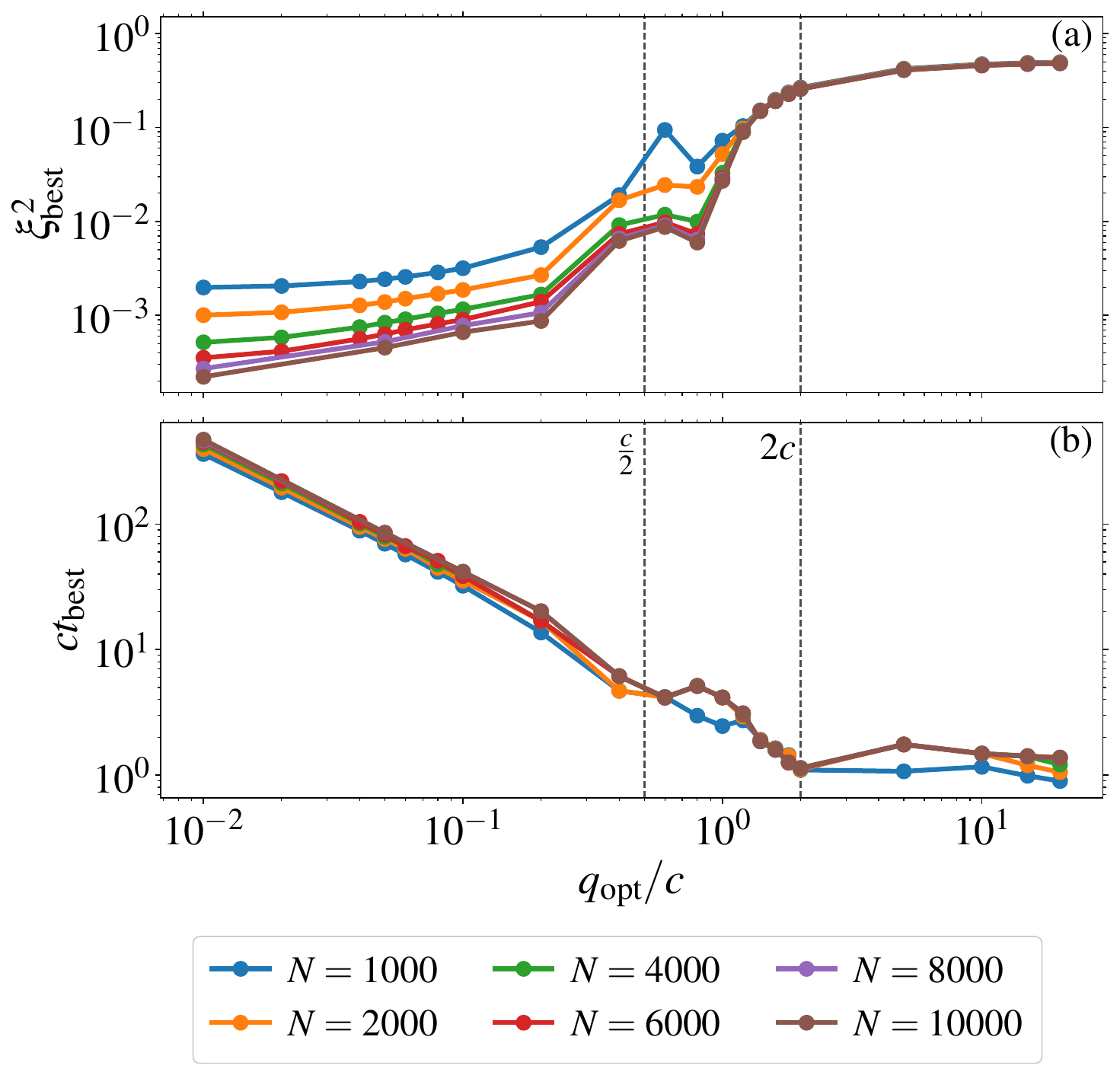}
    \caption{
    Performance of optical TACT beyond the perturbative regime. (a) Best squeezing and (b) best squeezing time versus $q_{\rm opt}/c$ for $f=1$ and $N=10^3$--$10^4$, from exact numerical simulations. 
    The two boundaries at $q_{\rm opt}=c/2$ and $q_{\rm opt}=2c$, marked by vertical dashed lines, separate three different squeezing dynamics. 
   }
    \label{fig:fig3}
\end{figure}

\emph{Beyond the perturbative regime--}
Towards $\Delta E$ and beyond, the squeezing dynamics is changed mainly by spin non-conservation. 
Deep in the perturbative regime, the total spin is conserved, giving the pure TACT. Beyond it, the mean-field spin length starts to oscillate.
For $q_{\rm opt}<c/2$ the oscillating spin length never crosses zero. Its oscillations modulate $\xi^2(t)$, but the TACT scaling with $J$ for both 
$\xi^2_{\rm best}$ and $t_{\rm best}$, present for $q_{\rm opt} \lesssim 0.1c$, is lost progressively as $q_{opt}$ approaches $\frac{c}{2}$, see Fig.~\ref{fig:fig3} for $f=1$. 
In this regime, $t_{\rm best}$ shortens to order of $c^{-1}$ as $q_{\rm opt}$ increases. 
When $q_{\rm opt}>c/2$, the spin length starts to cross zero periodically, at $t_n=(2n-1)K[\frac{c^{2}}{4q_{\rm opt}^2}]/(2q_{\rm opt})$, with $K$ the complete elliptic integral, see details in~\cite{SM}. 
In this regime, squeezing is lost at the first crossing that the anti-squeezed state cannot pass coherently, so $t_{\rm best}$ is attracted close to the crossing times, which are of the order of $c^{-1}$.
Once $q_{\rm opt}$ grows beyond the energy gap, $q_{\rm opt}>\Delta E$, quantum fluctuations are amplified parametrically below it and remain bounded above it. In this regime, the squeezing becomes $N$-independent, is reached within about $c^{-1}$, and degrades toward $\xi^2=1/2$ for $q_{\rm opt}> 2c$.

\begin{figure*}[]
  \centering
  \includegraphics[width=\textwidth]{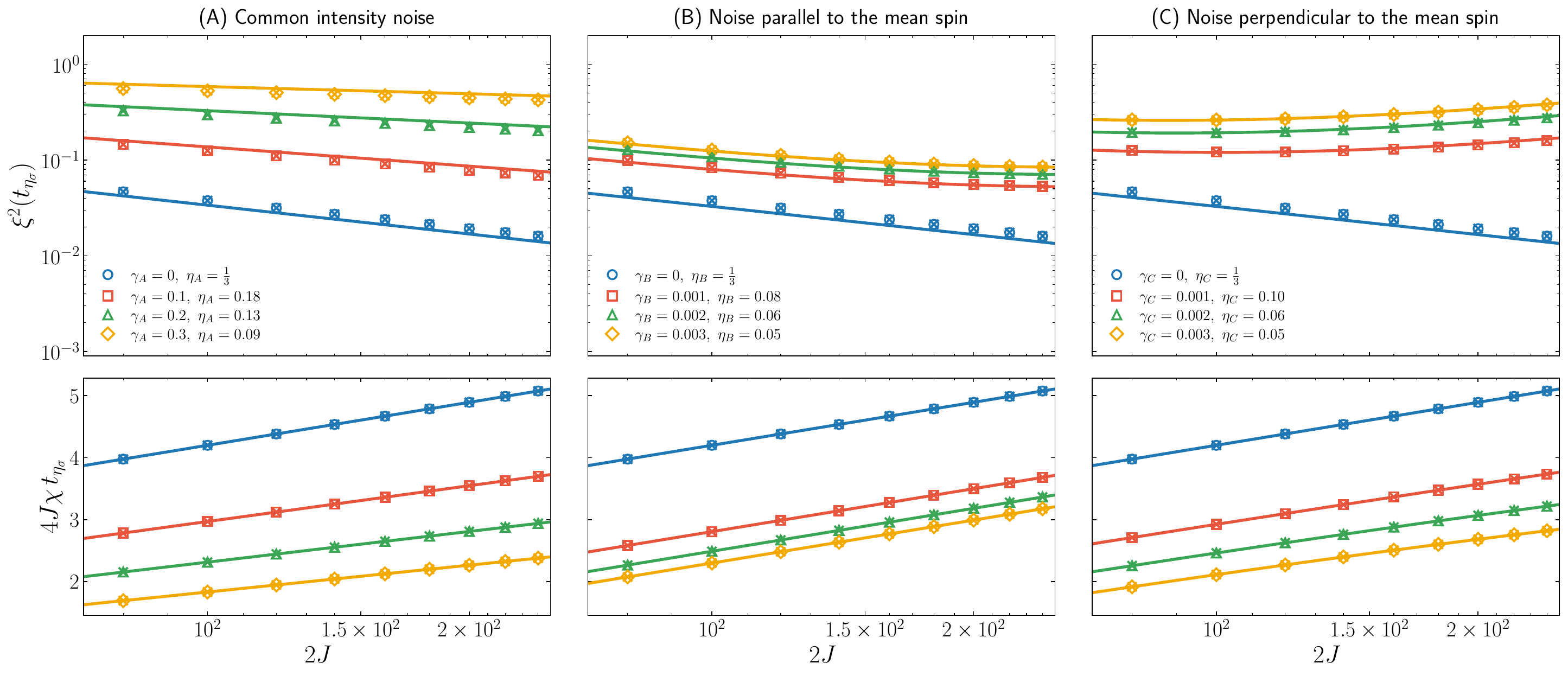}
  \caption{
  Scaling of spin squeezing parameter $\xi^2(t_{\eta_\sigma})$ (top row) at close to the best squeezing time $4J\chi\,t_{\eta_\sigma}$ (bottom row) as a function of $2J$ across noise channels $\sigma \in \{A, B, C\}$ for $f=1$ spinor BEC. Solid curves show HP predictions, open markers show results of numerical evaluation of the Lindblad equation with $\hat H^{(0)}=\hat H^{(0)}_{\rm TACT}$ (open points) and $\hat H^{(0)}= \hat H_{\rm Exact}$ (crosses). $\eta_\sigma$ is fixed for each noise strength, independently, from fixing the relative error between the HP and exact results, see~\cite{SM}. }
  \label{fig:3}
\end{figure*}

\emph{Collective noise--} 
Technical noise acts collectively on the BEC.
We consider three channels giving qualitatively different effects: (A) common intensity noise, (B) noise parallel and (C) noise perpendicular to the mean spin~\cite{SM}.
We solve the Lindblad equation $\dot{\hat\rho}=-i[\hat H_0,\hat\rho]-\Lambda_\sigma[\hat A_\sigma,[\hat A_\sigma,\hat\rho]]$ using a single Hermitian jump operator $\hat{\mathcal{L}}_\sigma= \sqrt{2 \Lambda_\sigma} \hat A_\sigma$ arising from classical white noise $\zeta_\sigma(t)$ coupled to the collective operator $\hat A_\sigma$ as $\hat H^{(0)} + \zeta_\sigma(t) \hat A_\sigma$, where $\sigma=A,\, B,\, C$ labels the noise channel. 

We approximate limits of spin squeezing due to collective dephasing for the TACT model $\hat H_0 = \hat H^{(0)}_{\rm TACT}$ with the two beams balanced within the HP approximation, at its validity time $t_\eta$, evaluated independently for each channel.

\emph{(A) Common intensity noise.} 
If both beams are derived from a single laser, its intensity fluctuations modulate the common twisting rate, $\chi\to\chi+\zeta_A(t)$, with $\langle\zeta_A(t)\zeta_A(t')\rangle=2\Lambda_A\delta(t-t')$. The corresponding noise operator, $\hat A_A=\hat H^{(0)}_{\mathrm{TACT}}/\chi$, commutes with the Hamiltonian, so the noise only randomizes the effective evolution time, without rotating the squeezing axes, and the master equation can be solved~\cite{SM}. With $\gamma_A=2J\Lambda_A/\chi$, the time close to the best squeezing time becomes $\chi t_{\eta_A}\simeq\ln(4\eta_AJ)/[4J(1+2\gamma_A)]$, at which
\begin{equation}
\xi^2_{\eta_A}\simeq\frac{1}{(1-\eta_A)^2(4\eta_AJ)^{1-d_A}},
\qquad d_A=\frac{4\gamma_A}{1+2\gamma_A}.
\label{eq:chA}
\end{equation}
For fixed $\gamma_A$, the noise thus lowers the scaling exponent continuously from $1$ to $1-d_A$, without introducing a noise-induced floor and spin squeezing survives as long as $\gamma_A<1/2$, i.e., $\Lambda_A<\chi/(4J)$. This is demonstrated in Fig.~\ref{fig:3} (A).

\emph{(B) Noise parallel to the mean spin.} 
Fluctuations of the bias field, or of the polarization-rotation frequency, give rise to a noise operator $\hat A_B=\hat J_x$ with rate $\Lambda_B$. This noise randomly rotates the squeezing ellipse around the mean spin and thereby leaks anti-squeezed fluctuations into the squeezed quadrature. Since $\hat A_B$ commutes with $\hat J_x$, the noise does not act on the mean spin directly, and for $\gamma_B=\Lambda_B/(2\chi J)\ll1$ both $\langle\hat J_x\rangle$ and $t_{\eta_B}$ coincide with their noiseless values to leading order~\cite{SM}.

The second moments can be obtained in closed form~\cite{SM}, giving at $t_{\eta_B}$
\begin{equation}
\xi^2_{\eta_B}\simeq\frac{1}{(1-\eta_B)^2}
\left[\frac{1}{4\eta_BJ}+2\gamma_B\eta_BJ\right].
\label{eq:chB_main}
\end{equation}
In contrast to channel A, the leakage produces a noise floor, which grows linearly with $J$ at fixed $\gamma_B$, see Fig.~\ref{fig:3}. The squeezing at $t_{\eta_B}$ is therefore optimal for $4\eta_BJ^*\simeq\sqrt{2/\gamma_B}$, where $\xi^*{}^2\simeq\sqrt{2\gamma_B}/(1-\eta_B)^2$.

\emph{(C) Noise perpendicular to the mean spin.} 
Fluctuations of the transverse magnetic field along $z$ give a noise operator $\hat A_C=\hat J_z$ with rate $\Lambda_C$, i.e., standard collective dephasing. This noise randomly rotates the mean spin about $z$. It adds the same fluctuations to both quadratures and reduces the mean spin directly.

The second moments again follow in closed form, including the covariance~\cite{SM}. With $\gamma_C=\Lambda_C/(2\chi J)$, the time close to the best squeezing becomes $T_{\eta_C} \equiv
4\chi Jt_{\eta_C}\simeq\ln[4\eta_C J/(1+\gamma_C J)]$, at which, to leading order in $J$,
\begin{equation}
\xi^2_{\eta_C}\simeq\frac{1}{(1-\eta_C)^2}
\left[\gamma_C J+\frac{1-(\gamma_C J)^2\,(1+T_{\eta_C}^2)}{4\eta_C J}\right].
\label{eq:chC}
\end{equation}
As in channel B, the noise floor grows with $J$ at fixed $\gamma_C$, but here it stems from direct diffusion of the squeezed quadrature rather than from leakage of the anti-squeezed one. The squeezing is optimal at $J^*\simeq1/(2\sqrt{\eta_C\gamma_C})$, where $\xi^*{}^2\simeq\sqrt{\gamma_C/\eta_C}/(1-\eta_C)^2$.

\emph{Conclusions--} 
The tensor light shift of two weak beams with orthogonal polarizations turns spinor BECs into a source of continuous TACT, with $\xi^2_{\rm best}\propto(fN)^{-1}$ reached at $q_{\rm opt} t_{\rm best} \propto \ln (f N)/(2 (2f-1))$. 
The TACT scaling survives up to $q_{\rm opt}\lesssim \Delta E/4$ for $f=1$. Collective noise either weakens the scaling or sets an optimal atom number. 
Reversing the light shift reverses the dynamics, enabling interaction-based readout with the same optical control.
Spontaneous photon scattering lies beyond our description. Its effect is set by the ratio of tensor light shift to scattering rate, which is favourable for lanthanide atoms. Together with their large spins and demonstrated tensor-light-shift control of single atoms~\cite{Chalopin2018}, this makes them a natural platform for optical TACT.

\emph{Acknowledgments.--}
E.W. acknowledges fruitful discussions with B. Laburthe-Tolra, B. Pasquiou, M. Robert-De-Saint-Vincent, L. Vernac, and the kind hospitality of the Laboratoire de Physique des Lasers.
We thank T. Roscilde for drawing our attention to spin squeezing in spinor BECs. 
This work was supported by the Polish National Science Center SHENG project DEC-2023/48/Q/ST2/00087 (NK, JG) and QuantERA DEC-2025/07/Y/ST2/00226 (EW).
Claude (Anthropic Opus 5.5) was used to edit the text and to provide Python code to prepare Fig. 1; all output was verified by the authors.

\bibliography{bibliography-v2}

\clearpage
\onecolumngrid
\begin{center}
{\large\bfseries Supplemental Material for\\[2pt]
``Optical two-axis counter-twisting in spinor Bose-Einstein condensates''}\\[12pt]
Navid Kazemiseresht, Jakub Grabarczyk, and Emilia Witkowska\\[4pt]
{\small\itshape \IOPPAS}
\end{center}
\vspace{18pt}
\twocolumngrid

\setcounter{section}{0}
\setcounter{equation}{0}
\setcounter{figure}{0}
\setcounter{table}{0}
\renewcommand{\thesection}{S\arabic{section}}
\renewcommand{\theequation}{S\arabic{equation}}
\renewcommand{\thefigure}{S\arabic{figure}}
\renewcommand{\thetable}{S\arabic{table}}
\renewcommand{\theHsection}{S\arabic{section}}
\renewcommand{\theHequation}{S\arabic{equation}}
\renewcommand{\theHfigure}{S\arabic{figure}}
\renewcommand{\theHtable}{S\arabic{table}}

\section{The energy gap}
\label{sec:gap}

In this section, we provide details of the computation of the energy gap $\Delta E = |E_{fN-2}-E_{fN}|$ between the $J = fN $ and $J = fN-2$ spin state manifolds.

The Hamiltonian in the single-mode approximation, Eq.~\eqref{eq:HSMA} of the main text, is
\begin{align}
\hat H_{\rm SMA}&=\sum_{\mathcal{F} {\rm even}}c_\mathcal{F} \hat P_\mathcal{F}\, ,\\
\hat P_\mathcal{F}&\equiv\frac12 \sum_{\mathcal{M}=-\mathcal{F}}^{\mathcal{F}}
\hat{\mathcal{A}}^\dagger_{\mathcal{F},\mathcal{M}}
\hat{\mathcal{A}}_{F,\mathcal{M}} \, ,\\
\hat{\mathcal{A}}_{\mathcal{F},\mathcal{M}}&=\sum_{{m_f},{m_f}'}\langle \mathcal{F},\mathcal{M}|f,{m_f};f,{m_f}'\rangle\,\hat a_{m_f}\hat a_{{m_f}'} .
\end{align}
The completeness of the Clebsch-Gordan coefficients $\sum_{\mathcal{F},\mathcal{M}} \langle f,{m_f};f,{m_f}'|\mathcal{F},\mathcal{M}\rangle\langle \mathcal{F},\mathcal{M}|f,{m_f}'';f,{m_f}'''\rangle = \delta_{{m_f},{m_f}''}\,\delta_{{m_f}',{m_f}'''}$ gives
\begin{equation}
\sum_{\mathcal F}\hat P_\mathcal{F}=\frac12\sum_{{m_f},{m_f}'}\hat a_{m_f}^\dagger\hat a_{{m_f}'}^\dagger\hat a_{{m_f}'}\hat a_{m_f}=\frac{\hat N(\hat N-1)}2 .
\label{eq:Psum}
\end{equation}
so $\hat P_\mathcal{F}$ counts the pairs of atoms with total pair spin $\mathcal{F}$. Each $\hat P_\mathcal{F}$ is a rotational scalar and commutes with $\hat{ J}^2$ and $\hat J_z$.

In the manifold $J=fN$ the spin state 
$|J,J\rangle=(N!)^{-1/2}(\hat a_f^\dagger)^N|0\rangle$ contains only $\mathcal{F}=2f$, therefore we have
\begin{equation}
E_{fN}=c_{2f}\,\frac{N(N-1)}{2}
\end{equation}
and for all other $2fN+1$ Dicke states $|J,M\rangle$ as the Hamiltonian commutes with $\hat J_z$ .

The subspace with $M=fN-1$ has one atom in ${m_f}=f-1$ and is occupied by the state $\hat J_-|fN,fN\rangle$ of the manifold $J=fN$. No multiplet with $J=fN-1$ exists.

The subspace with $M=fN-2$ has two characteristic states. 
The state $\hat J_-^2|fN,fN\rangle$ having $M=fN-2$ belongs to $J=fN$.
However, the state
\begin{align}
|\psi\rangle&\propto\hat B^\dagger(\hat a_f^\dagger)^{N-2}|0\rangle,\label{eq:psiB}\\
\hat B&\equiv\hat{\mathcal{A}}_{2f-2,2f-2}=2C_1\,\hat a_f\hat a_{f-2}+C_2\,\hat a_{f-1}^2 ,\label{eq:Bop}
\end{align}
is the highest-weight state of a unique multiplet with $J=fN-2$,
i.e., $N-2$ atoms in ${m_f}=f$ plus one pair in the state $|\mathcal F{=}2f{-}2,\mathcal M{=}2f{-}2\rangle$~\cite{long}.
The corresponding Clebsch-Gordan coefficients $C_1=\langle2f-2,2f-2|f,f;f,f-2\rangle$ and $C_2=\langle2f-2,2f-2|f,f-1;f,f-1\rangle$. 
Both $C_1$ and $C_2$ have $\mathcal M=\mathcal F$, for which the Clebsch-Gordan coefficients are known in closed form~\cite{WolframCG}:
\begin{equation}
C_1^2=\frac{f}{4f-1},\qquad C_2^2=\frac{2f-1}{4f-1}.
\label{eq:C1C2}
\end{equation}
One can show that $\hat J_+$ annihilates $|\psi\rangle$. It is because $[\hat J_+,\hat a_f^\dagger]=0$, as ${m_f}=f$ is the top level, and $[\hat J_+,\hat B^\dagger]=0$ with $\mathcal M=\mathcal F$, so we have $\hat J_+|\psi\rangle=0$. 
Therefore, $|\psi\rangle$ is a highest-weight state with $J=M=fN-2$. 

Each $\hat P_\mathcal F$ commutes with $\hat J^2$ and $\hat J_z$, and therefore $\hat P_\mathcal F|\psi\rangle=p_\mathcal F|\psi\rangle$, leading to
\begin{equation}
E_{fN-2}=\sum_\mathcal F c_\mathcal F\,p_\mathcal F .
\end{equation}
In the above sum, only $\mathcal F=2f$ and $2f-2$ contribute.
From the completeness of the Clebsch-Gordan coefficients, we have 
\begin{equation}
\sum_\mathcal F p_\mathcal F=p_{2f}+p_{2f-2}=\frac{N(N-1)}2 ,
\end{equation}
i.e., $p_{2f}=N(N-1)/2-p_{2f-2}$. 
This gives $E_{fN-2}=c_{2f}p_{2f}+c_{2f-2}p_{2f-2}$, and therefore
\begin{equation}
E_{fN-2}=c_{2f}\frac{N(N-1)}2+(c_{2f-2}-c_{2f})\,p_{2f-2}.
\label{eq:Ep}
\end{equation}
So, now we need to calculate $p_{2f -2}$.
We use the fact that
\begin{align}
\hat P_{2f-2}|\psi\rangle&=\frac12\sum_{\mathcal M=-(2f-2)}^{2f-2}\hat{\mathcal A}^\dagger_{2f-2,\mathcal M}\hat{\mathcal A}_{2f-2,\mathcal M}|\psi\rangle\nonumber\\
&=\frac12\hat{\mathcal A}^\dagger_{2f-2,2f-2}\hat{\mathcal A}_{2f-2,2f-2}|\psi\rangle=\frac12\hat B^\dagger\hat B|\psi\rangle ,
\end{align}
therefore,
\begin{align}
p_{2f -2}|\psi\rangle&=\frac12\hat B^\dagger\hat B|\psi\rangle .
\end{align}

Let $|\psi_{N-2}\rangle=(\hat a_f^\dagger)^{N-2}|0\rangle$, so that $|\psi\rangle\propto\hat B^\dagger|\psi_{N-2}\rangle$. 
The state $|\psi_{N-2}\rangle$ has no atoms in ${m_f}=f-1$ and $f-2$, and it is a reason why $\hat B|\psi_{N-2}\rangle=0$, and $\hat B\hat B^\dagger|\psi_{N-2}\rangle=[\hat B,\hat B^\dagger]|\psi_{N-2}\rangle$. 
Now, one needs to compute the commutator $[\hat B,\hat B^\dagger]$ using the definition (\ref{eq:Bop}).
The calculations give:
\begin{equation}
[\hat B,\hat B^\dagger]=4C_1^2\big(\hat n_f+\hat n_{f-2}+1\big)+C_2^2\big(4\hat n_{f-1}+2\big).
\end{equation}
When acting on the state $|\psi_{N-2}\rangle$, where $n_f=N-2$ and $n_{f-1}=n_{f-2}=0$, 
we obtained $\hat B\hat B^\dagger|\psi_{N-2}\rangle=n_B|\psi_{N-2}\rangle$ with
\begin{equation}
n_B=4C_1^2(N-1)+2C_2^2=\frac{2(2fN-1)}{4f-1}.
\end{equation}
where in the last step we used the expressions for $C_{1/2}$, Eqs.(\ref{eq:C1C2}) calculated before. 
Then $\hat B^\dagger\hat B|\psi\rangle\propto\hat B^\dagger(\hat B\hat B^\dagger|\psi_{N-2}\rangle)=n_B\,\hat B^\dagger|\psi_{N-2}\rangle$, i.e., $\hat B^\dagger\hat B|\psi\rangle=n_B|\psi\rangle$ exactly, and
\begin{equation}
p_{2f-2}=\frac {n_B}{2}=\frac{2fN-1}{4f-1}.
\end{equation}

By combining all the results, we have the following expression for the energy gap:
\begin{align}
\Delta E & = |E_{fN-2}-E_{fN}|\,\nonumber\\
=&|c_{2f-2}-c_{2f}|\frac{2fN-1}{4f-1}=|c_1|(2fN-1),
\end{align}
with $c_1\equiv(c_{2f}-c_{2f-2})/(4f-1)$. The expression for the energy gap provided in the main text is $\Delta E=|c_1|(2fN-1)$, valid for any integer $f$. 

For $f=1,2,3$ the definition of the energy gap gives $c_1=(c_2-c_0)/3$, $(c_4-c_2)/7$, and $(c_6-c_4)/11$, which are the coefficients of $\hat{J}^2/2$ in the standard decomposition of $\hat H_{\rm SMA}$ presented in~\cite{kawaguchi2012}. 
For $f=1$, for example, $\hat H_{\rm SMA}=\frac{c_0+2c_2}{6}\hat N(\hat N-1)+\frac{c_1}{2}(\hat J^2-2\hat N)$, and $\frac{c_1}2[fN(fN+1)-(fN-2)(fN-1)]=c_1(2N-1)$ reproduces the result.

The sign of $c_1$ determines the respective locations of two manifolds. For $c_1<0$ (ferromagnetic) the manifold $J=fN$ lies below $J=fN-2$, for $c_1>0$ above it.

The unit of energy used in our work is $c=|c_1|N=|g_{2f}-g_{2f-2}|\rho/(4f-1)$, where $\rho=N \int d^3 r|\phi(r)|^4$ is the mean density and $g_F=4\pi\hbar^2a_F/m$.
For $^{87}$Rb with $f=1$, $a_2-a_0\approx-1.4\,a_{\rm B}$~\cite{kawaguchi2012}, which gives $c/h\approx3.6$\,Hz at $\rho=10^{14}$\,cm$^{-3}$ and $\hbar/c\approx44$\,ms~\cite{Mao2023}.

\section{Projection of the tensor light shift onto the maximal-spin manifold}
\label{sec:proj}

For $|q_{\rm opt}|\ll\Delta E$, a beam with linear polarization $\mathbf e$ acts on the maximal-spin manifold through $\hat H^{(0)}=\hat P\hat V_{\mathbf e}\hat P$, where
\begin{equation}
\hat V_{\mathbf e}=q_{\rm opt}\sum_{{m_f},{m_f}'}\hat a^\dagger_{m_f}\big[(\mathbf f\cdot\mathbf e)^2\big]_{{m_f}{m_f}'}\hat a_{{m_f}'}
\label{eq:Ve}
\end{equation}
is the many-body tensor light shift and $\hat P=\sum_M|J,M\rangle\langle J,M|$, with $J=fN$, is the projector onto the multiplet $J=fN$ (Sec.~\ref{sec:gap}).

Here we show details of calculations to show that $\hat H^{(0)}$ is the collective twisting model.

First we notice that an arbitrary polarization $\mathbf e$ can be transformed to $\mathbf e=\mathbf e_z$ by rotational invariance.
One can always choose an axis $\mathbf n$ and an angle $\theta$ such that the many-body rotation $\hat U_R=e^{-i\theta\,\mathbf n\cdot\hat{\mathbf J}}$ satisfies $\hat U_R\hat J_z\hat U_R^\dagger=\hat{\mathbf J}\cdot\mathbf e$. 
Therefore, the inverse rotation can be applied to our finite results for $\mathbf e=\mathbf e_z$. 

It is thus sufficient to consider $\mathbf e=\mathbf e_z$, for which
\begin{equation}
\hat V_{\mathbf e_z}=q_{\rm opt}\sum_{{m_f}}{m_f}^2\,\hat a^\dagger_{m_f}\hat a_{m_f} .
\label{eq:Vz}
\end{equation}
It can also be written as
\begin{equation}
\hat V_{\mathbf e_z}=q_{\rm opt}\frac{f(f+1)}3\hat N+q_{\rm opt}\sqrt{\frac23}\,\hat T^{(2)}_0,
\label{eq:Vzsplit}
\end{equation}
where
\begin{align}
\hat T^{(2)}_0&=\sum_{{m_f}}\frac{3{{m_f}}^2-f(f+1)}{\sqrt6}\,\hat a^\dagger_{{m_f}}\hat a_{{m_f}} 
\label{eq:T0many}
\end{align}
is the $\mu=0$ component of the rank-2 spherical tensor
~\cite{Varshalovich1988}.
Finally, when projected over $\hat P$, effective Hamiltonian is
\begin{equation}
    \hat H^{(0)}=\hat P\hat V_{\mathbf e}\hat P = q_{\rm opt} \frac{Nf(f+1)}3 +q_{\rm opt}\sqrt{\frac23}\,\hat P \hat T^{(2)}_0 \hat P \, ,
    \label{eq:h0t2}
\end{equation}
and we need the matrix elements of $\hat T^{(2)}_0$.

For any rank-2 tensor $\hat T^{(2)}_\mu$ and any multiplet $|J,M\rangle$ one can apply Wigner-Eckart theorem to obtain:
\begin{equation}
\langle J,M|\hat T^{(2)}_\mu|J,M'\rangle=\langle J,M';2,\mu|J,M\rangle\,\frac{\langle J\|\hat T^{(2)}\|J\rangle}{\sqrt{2J+1}} .
\label{eq:WE}
\end{equation}
The dependence on $M$, $M'$, and $\mu$ is entirely in the Clebsch-Gordan coefficient, which is the same for every rank-2 tensor. The operator enters only through the reduced matrix element $\langle J\|\hat T^{(2)}\|J\rangle$. 
In our case $\mu=0$ and the Clebsch-Gordan coefficient is
\begin{equation}
\langle J,M;2,0|J,M'\rangle=\frac{3M^2-J(J+1)}{\sqrt{(2J-1)J(J+1)(2J+3)}} \delta_{M, M'}.
\end{equation}

Now we need to compute $\langle J\|\hat T^{(2)}\|J\rangle$, which is independent of $M$. Therefore, we can use (\ref{eq:WE}) for $J=M$ on the left-hand side and in the Clebsch-Gordan coefficients,
\begin{equation}
\langle J\|\hat T^{(2)}\|J\rangle = \sqrt{2J+1} \frac{\langle J,J|\hat T^{(2)}_\mu|J,J\rangle}{
\langle J,J;2,\mu|J,J\rangle}\,
  .
\end{equation}
The matrix element $\langle J,J|\hat T^{(2)}_\mu|J,J\rangle$ can be computed directly from the definition (\ref{eq:T0many}), in the state $|J,J\rangle=|N,0,\dots,0\rangle$ where all atoms are in ${{m_f}}=f$, i.e., $n_f=N$ and all other $n_{{m_f}}=0$. It is
\begin{equation}
\langle J,J|\hat T^{(2)}_0|J,J\rangle=N\,\frac{3f^2-f(f+1)}{\sqrt6}=\frac{Nf(2f-1)}{\sqrt6}.
\label{eq:T0JJ}
\end{equation}
Therefore, we have
\begin{equation}
\langle J\|\hat T^{(2)}\|J\rangle=Nf(2f-1)\sqrt{\frac{(2J+1)(J+1)(2J+3)}{6J(2J-1)}} .
\label{eq:redatom}
\end{equation}

Now we have all the necessary ingredients. 
Returning to (\ref{eq:h0t2}), and we express the projected rank-2 tensor as
\begin{equation}
\hat P\hat T^{(2)}_0\hat P=\sum_M t_M\,|J,M\rangle\langle J,M|,
\end{equation}
where only $M=M'$ contributes, 
with
\begin{align}
t_M&=\frac{\langle J\|\hat T^{(2)}\|J\rangle}{\sqrt{2J+1}}\,\langle J,M;2,0|J,M\rangle \nonumber \\
& =\frac{2f-1}{2J-1}\,\frac{3M^2-J(J+1)}{\sqrt6},
\end{align}
where we used $Nf=J$. The number $3M^2-J(J+1)$ is the eigenvalue of $3\hat J_z^2-\hat{\mathbf J}^2$ on $|J,M\rangle$, so
\begin{equation}
\hat P\hat T^{(2)}_0\hat P=\frac{2f-1}{2J-1}\,\frac{3\hat J_z^2-\hat{\mathbf J}^2}{\sqrt6}\,\hat P .
\label{eq:PT0P}
\end{equation}

Inserting Eq.~\eqref{eq:PT0P} into Eq.~\eqref{eq:Vzsplit}, with $\hat N=N$ and $\hat{\mathbf J}^2=J(J+1)$ in this manifold,
\begin{align}
\hat P\hat V_{\mathbf e_z}\hat P&=q_{\rm opt}\Big[\frac{Nf(f+1)}3+\frac{2f-1}{2J-1}\Big(\hat J_z^2-\frac{J(J+1)}3\Big)\Big]\hat P\nonumber\\
&=\big[\chi_{\rm opt}\hat J_z^2+C\big]\hat P,
\end{align}
with
\begin{equation}
\chi_{\rm opt}=q_{\rm opt}\frac{2f-1}{2J-1},\qquad C=q_{\rm opt}\frac{J(J-f)}{2J-1}.
\end{equation}

The constant $C$ shifts all states of the manifold equally and drops out of the dynamics.

The same holds for any polarization $\mathbf e$ after the inverse rotation, leading to the substitution of $\hat J_z$ by $\hat{\mathbf J}\cdot\mathbf e$.

\emph{Explicit check for $\mathbf e=\mathbf e_z$.} The matrix elements of the projected light shift are
\begin{equation}
\big(\hat H^{(0)}\big)_{M,M'}=q_{\rm opt}\sum_{{m_f}=-f}^{f}m_f^2\,\langle J,M|\hat a^\dagger_{m_f}\hat a_{m_f}|J,M'\rangle,
\end{equation}
with $|J,M\rangle=\sqrt{\frac{(J+M)!}{(2J)!(J-M)!}}\,\hat J_-^{J-M}|J,J\rangle$. Using
\begin{equation}
\hat a_{m_f}\hat J_-^{x}=\sum_{k=0}^{x}\binom{x}{k}\Big(\prod_{l=0}^{k-1}\alpha_{f,m_f+l}\Big)\hat J_-^{x-k}\hat a_{m_f+k},
\end{equation}
where $x=J-M$
and $\alpha_{f,m}=\sqrt{(f-m)(f+m+1)}$, one finds
\begin{multline}
\langle J,M|\hat a^\dagger_{m_f}\hat a_{m_f}|J,M'\rangle\\
=N\,\frac{\binom{2f}{f-m_f}}{\binom{2J}{J+M}}\binom{2J-2f}{J-f+M-m_f}\,\delta_{M,M'} .
\end{multline}
Summing over $m_f$ reproduces $\hat H^{(0)}=q_{\rm opt}\frac{2f-1}{2J-1}\hat J_z^2+{\rm const}$.

\section{experimental implementation in the presence of bias field}

In experiments, a bias field $B$ sets the quantization axis and adds a linear Zeeman term $p\hat J_{\mathbf b}$, with $p$ the Larmor frequency and $\mathbf b$ the field direction. This term does not commute with Eq.~\eqref{eq:heff-st-dick-TACT} of the main text: for $|p|\gg\chi J$, the Larmor precession averages TACT either into OAT ($\mathbf b\parallel\mathbf e_z$) or to zero ($\mathbf b\parallel\mathbf e_x$). We therefore align the field with the initial mean spin, $\mathbf b=\mathbf e_x$, and let both beams propagate along $x$, with their linear polarizations co-rotating about $x$ at the Larmor frequency. In the frame rotating with the spin, the polarizations are then static and Eq.~\eqref{eq:heff-st-dick-TACT} is recovered exactly.
The quadratic Zeeman shift $q_Z$ projects, like the tensor light shift, onto a collective term $\chi_Z\hat J_x^2$ with $\chi_Z=q_Z(2f-1)/(2J-1)$; since $\hat J_x^2=\hat J^2-\hat J_y^2-\hat J_z^2$, it only shifts $\chi^{(1,2)}_{\rm opt}\to\chi^{(1,2)}_{\rm opt}-\chi_Z$, so that TACT is restored by the beam balance $q^{(1)}_{\rm opt}+q^{(2)}_{\rm opt}=2q_Z$. Residual fluctuations of the bias field or of the polarization-rotation frequency leave a fluctuating term $\propto\hat J_x$, analyzed below as channel B. Alternatively, the scheme can be operated in a nearly vanishing field, $|p|\ll\chi J$.

\section{Exact method to simulate spin-1 BECs}
\label{exact}

The numerical results are obtained by propagating the full spin-1 Hamiltonian (in units of $c=1$),
\begin{equation}
\hat{H}_{\mathrm{Exact}} = -\frac{1}{2N}\hat{{J}}^2 - q_{\mathrm{opt}} \sum_{i=1}^{N} \left(\hat{f}_{z,i}^2 - \hat{f}_{y,i}^2\right)
\end{equation}
in the Fock basis $|a,b,c\rangle$ of $N$ bosons occupying the hyperfine sublevels $m_f = -1, 0, +1$ ($f=1$), initialized in the spin coherent state along $+x$. In this basis, $\hat{H}_{\mathrm{Exact}}$ couples each state $|a,b,c\rangle$ to at most four neighboring states, $(a\pm 1, b\mp 2, c\pm 1)$ from $\hat{\mathbf{J}}^2$ and $(a\pm 1, b, c\mp 1)$ from the single particle anisotropy, whose positions follow from closed form index shifts. This structure allows us to evaluate $\hat{H}_{\mathrm{Exact}}|\psi\rangle$ directly via precomputed index and weight arrays (a stencil method) without ever constructing or storing a sparse matrix.

Time evolution over each step $\Delta t$ is computed via a Chebyshev expansion of $e^{-i\hat{H}_{\mathrm{Exact}}\Delta t}$, rescaling $\hat{H}_{\mathrm{Exact}}$ onto $[-1,1]$ using the spectral bounds $\left[-\frac{N+1}{2}-q_{\mathrm{opt}}N,\, q_{\mathrm{opt}}N\right]$ (padded by $10^{-3}$ of the spectral width). Because the truncation error decays exponentially with the expansion order $K$ (chosen such that $2|J_K(a\Delta t)| < 10^{-15}$, typically tens to a few hundred matrix vector products, or matvecs, per step), the cumulative cost over a fixed time window $[0, t_{\max}]$ scales as $\mathcal{O}(N t_{\max}/2)$ matvecs and is insensitive to the choice of $\Delta t$ once converged. At every step, we evaluate the spin squeezing parameter $\xi^2(t) = 2N\,\mathrm{Var}_{\min}(\hat{J}_\perp)/|\langle\hat{\mathbf{J}}\rangle|^2$ from the collective spin covariance matrix projected orthogonal to $\langle\hat{\mathbf{J}}\rangle$, and extract $\xi^2_{\mathrm{best}}$ and $t_{\mathrm{best}}$ as its global minimum within the simulated window.

All state vectors and stencil arrays reside on a GPU in double precision using JAX, requiring only a small number of vectors of dimension $(N+1)(N+2)/2$ ($\approx 5\times 10^7$ complex amplitudes for $N=10^4$). A single $(N, q_{\mathrm{opt}})$ run takes a few minutes for $N=10^3$ and roughly
$2\text{--}15$ hours for $N=10^4$ on a single consumer GPU (NVIDIA GeForce RTX 5070 Ti, 16\,GB),
making exact quantum dynamics for $N=10^4$ atoms possible.

\section{Holstein-Primakoff for two-axis counter-twisting}
\label{sec:tact}

We show here how the Holstein-Primakoff description can be applied to approximate the squeezing dynamics.
We start with $\hat H^{(0)}=\chi(\hat J_z^2-\hat J_y^2)$ and expand it around the saddle point located at $+x$ axis. In the large $J$ limit, we map the spin operators in the following way:
\begin{align}
\hat J_x &\simeq J-\hat a^\dagger\hat a, \\
\hat J_y &\simeq \sqrt{J}\,\hat x, \\
\hat J_z &\simeq \sqrt{J}\,\hat p, \\
[\hat x,\hat p] &= i,
\end{align}
so that $[\hat J_y,\hat J_z]\simeq iJ\simeq i\hat J_x$. 
Within this mapping, we have $\hat J_x = J-\hat n,\qquad
\hat J_y+i\hat J_z \simeq \sqrt{2J}\,\hat a,\qquad
\hat J_y-i\hat J_z \simeq \sqrt{2J}\,\hat a^\dagger
$. All relevant commutation relations useful for HP analysis are listed in~Tab.~\ref{tab:commutators}.

\begin{table}[b]
\caption{\label{tab:commutators}
Commutators $[\hat A,\hat B]$ (row $\hat A$, column $\hat B$) of the
HP quadratures $\hat x$, $\hat p$, the number operator
$\hat n=\hat a^\dagger\hat a=\tfrac12(\hat x^2+\hat p^2-1)$, $2J\,\hat a^\dagger \hat a = \hat u^2 + \hat v^2 - J$ and the squeezed
and anti-squeezed quadratures $\hat u=\sqrt{J/2}\,(\hat x-\hat p)$ and
$\hat v=\sqrt{J/2}\,(\hat x+\hat p)$, which follow from $[\hat x,\hat p]=i$.}
\begin{ruledtabular}
\begin{tabular}{cccccc}
$[\hat A,\hat B]$ & $\hat x$ & $\hat p$ & $\hat n$ & $\hat u$ & $\hat v$ \\
\hline
$\hat x$ & $0$ & $i$ & $i\hat p$ & $-i\sqrt{J/2}$ & $i\sqrt{J/2}$ \\
$\hat p$ & $-i$ & $0$ & $-i\hat x$ & $-i\sqrt{J/2}$ & $-i\sqrt{J/2}$ \\
$\hat n$ & $-i\hat p$ & $i\hat x$ & $0$ & $-i\hat v$ & $i\hat u$ \\
$\hat u$ & $i\sqrt{J/2}$ & $i\sqrt{J/2}$ & $i\hat v$ & $0$ & $iJ$ \\
$\hat v$ & $-i\sqrt{J/2}$ & $i\sqrt{J/2}$ & $-i\hat u$ & $-iJ$ & $0$ \\
\end{tabular}
\end{ruledtabular}
\end{table}

Defining the rotated quadratures along squeezed and anti-squeezed directions
\begin{align}
\hat u &= \sqrt{J/2}\,(\hat x-\hat p)=\frac{\hat J_y-\hat J_z}{\sqrt2}, \\
\hat v &= \sqrt{J/2}\,(\hat x+\hat p)=\frac{\hat J_y+\hat J_z}{\sqrt2},
\end{align}
the TACT Hamiltonian becomes
\begin{equation}
\hat H^{(0)}\simeq -\chi J\left(\hat x^2-\hat p^2\right)
= -\chi\left(\hat u\hat v+\hat v\hat u\right),
\end{equation}
giving $\hat u(t)=e^{-2\chi J t}\,\hat u(0)$ squeezed and
$\hat v(t)=e^{+2\chi J t}\,\hat v(0)$ anti-squeezed.
Therefore, we have
\begin{align}
    \langle\hat u^2(t) \rangle&= \langle\hat u^2 (0)\rangle e^{-4 \chi J t},\\
    \langle\hat v^2(t) \rangle&= \langle\hat v^2 (0)\rangle e^{4 \chi J t},
\end{align} 
respectively, with $ \langle\hat u^2(0) \rangle =  \langle\hat v^2(0) \rangle = J/2$.

Because $\langle \hat J_x \rangle \simeq J - \langle \hat a^\dagger \hat a \rangle$,
this term can be rewritten using the identity
$2J\,\hat a^\dagger \hat a = \hat u^2 + \hat v^2 - J$.
For the initial spin coherent state polarized along $+x$, i.e., the
HP vacuum, one has
\begin{equation}
    \langle \hat J_x \rangle \simeq J - \sinh^2(2\chi J t).
    \label{eq:Jx_mean}
\end{equation}
This result holds as long as the depletion of the mean spin is small,
$\langle \hat a^\dagger \hat a \rangle \ll J$. Therefore, we introduce the parameter $\eta$, such that $\langle \hat a^\dagger \hat a \rangle (t_\eta) =\eta J$, which controls the time range where the HP linearization remains applicable.

\begin{figure}
    \includegraphics[width=0.485\textwidth]{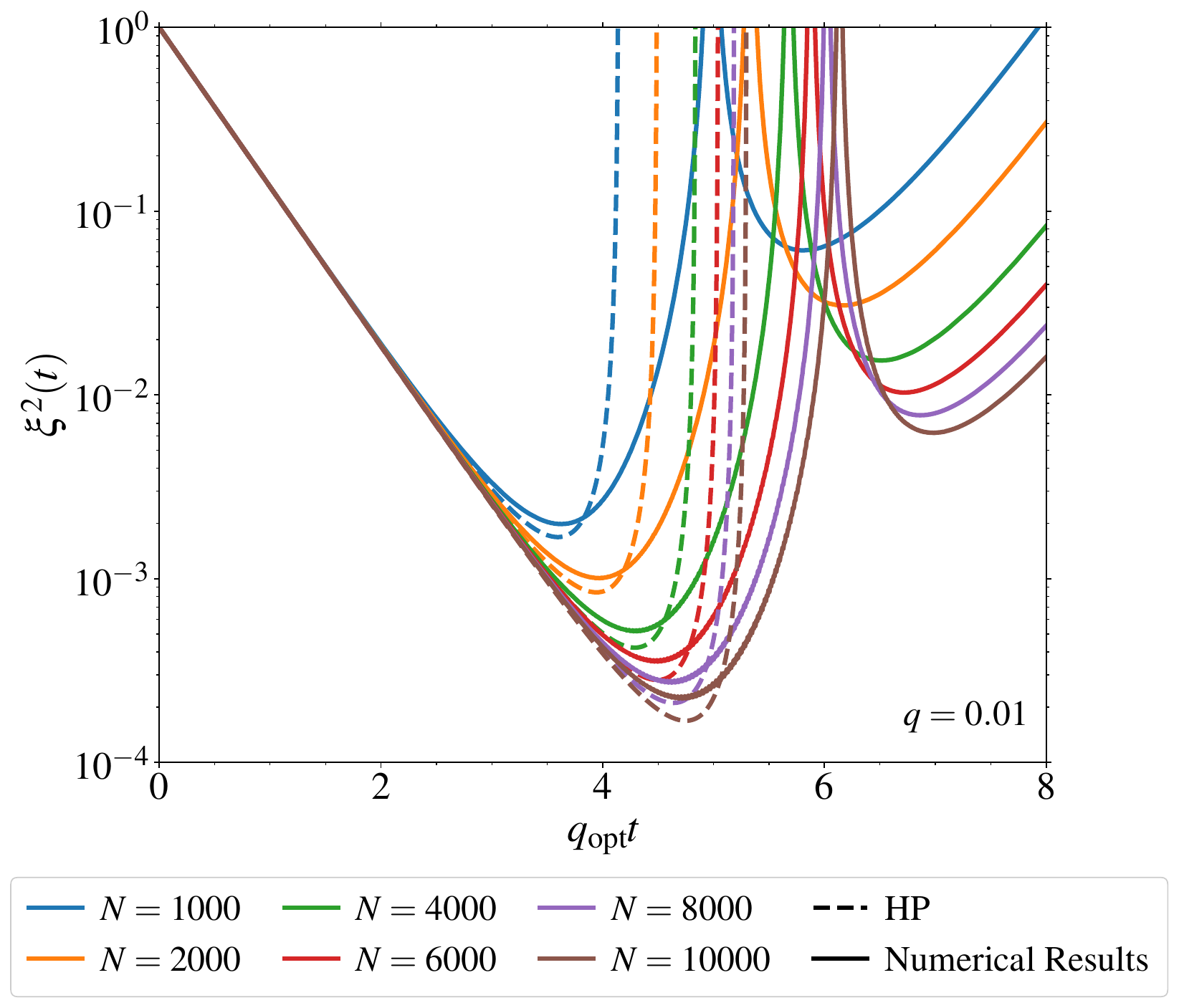}
    \caption{Spin squeezing parameter versus time for $q_{\rm opt}=0.01c$ and $N=10^3$–$10^4$ and balanced beams. Numerical results using the exact Hamiltonian are marked by solid lines and HP prediction, Eq.~\eqref{eq:xi_lin} by dashed ones. The HP result reproduces the exponential decrease and its $N$ dependence up to the vicinity of the best squeezing, where the approximation breaks down.}
    \label{HPvsNum}
\end{figure}

In the HP approximation, the spin squeezing parameter
$\xi^2 = 2J\,(\Delta \hat J_{\perp})^2_{\min}/\langle \hat J_x\rangle^2$
is set by the variance of the squeezed quadrature $\hat u$
(note that $\langle \hat u\rangle = 0$), so that
\begin{equation}
    \xi^2=\frac{2 J \langle\hat u^2 \rangle}{\left( J - \langle \hat a^\dagger \hat a \rangle\right)^2}=
    \frac{2 J \langle\hat u^2 \rangle}{\left[ J -
    \frac12
    \left(
    \frac{\langle\hat u^2 \rangle+ \langle\hat v^2\rangle}{J} -1 \right ) \right]^2},
\end{equation}
which gives
\begin{equation}
\xi^2=\frac{e^{-4 \chi J t}}{\left[ 1-\frac{1}{J} \sinh^2 (2 \chi J t) \right]^2}.
\label{eq:xi_lin}
\end{equation}
In Fig.\ref{HPvsNum} we test this prediction against full numerical simulations using $\hat{H}_{\rm Exact}$ as defined in the main text.
For the exact dynamics, the first minimum of $\xi^2$ is reached at
\begin{align}\label{eq:ideal_lin}
2J\xi^2_{\mathrm{best}}&=\kappa\simeq 4,\\
\chi t_{\mathrm{best}}&\simeq\ln(\frac{4}{3}J)/(4J),
\end{align}
and agrees with the scaling law predicted in ~\cite{kajtoch2015}.

At $t_{\mathrm{best}}$, the depletion $\langle \hat a^\dagger \hat a\rangle$ is a
sizable fraction of $J$, so the best squeezing time lies at the edge of the
validity of the HP approximation. Therefore, whenever we use the HP method, we
work at times close to the best squeezing time, $t_\eta$, parametrized by the
relative depletion
$\eta \equiv \langle \hat a^\dagger \hat a\rangle/J \simeq e^{4\chi J t}/(4J)$,
which controls the validity of the method. At
$\chi t_{\eta} \simeq \ln(4\eta J)/(4J)$, the mean spin is
$\langle \hat J_x\rangle \simeq (1-\eta)J$, and Eq.~\eqref{eq:xi_lin} gives
$\xi_{\eta}^2 \simeq \left[4 \eta J (1-\eta)^{2}\right]^{-1}$. This expression is
minimal for $\eta=1/3$, which yields $2J\xi^2_{1/3}\simeq 27/8$ at
$\chi t_{1/3}\simeq \ln(4J/3)/(4J)$. These values have the same scaling law with $J$
as in~\cite{kitagawa1993,kajtoch2015}.

For unequal light shifts, we have
$\hat H^{(0)}=\chi^{(1)}_{\mathrm{opt}}\hat J_z^2+\chi^{(2)}_{\mathrm{opt}}\hat J_y^2
\simeq J\big(\chi^{(2)}_{\mathrm{opt}}\hat x^2+\chi^{(1)}_{\mathrm{opt}}\hat p^2\big)$.
The Heisenberg equations of motion,
\begin{align}
\dot{\hat x}&=2J\chi^{(1)}_{\mathrm{opt}}\,\hat p,\\
\dot{\hat p}&=-2J\chi^{(2)}_{\mathrm{opt}}\,\hat x,
\end{align}
combine into
\begin{equation}
\ddot{\hat x}=-4J^2\chi^{(1)}_{\mathrm{opt}}\chi^{(2)}_{\mathrm{opt}}\,\hat x .
\end{equation}
The state polarized along $\hat J_x$, i.e., the origin of the $(\hat x,\hat p)$ plane, therefore remains a saddle point whenever $\chi^{(1)}_{\mathrm{opt}}\chi^{(2)}_{\mathrm{opt}}<0$, or equivalently $q^{(1)}_{\mathrm{opt}}q^{(2)}_{\mathrm{opt}}<0$, with squeezing rate
\begin{equation}
\lambda=2J\sqrt{\big|\chi^{(1)}_{\mathrm{opt}}\chi^{(2)}_{\mathrm{opt}}\big|}
\simeq|2f-1|\sqrt{\big|q^{(1)}_{\mathrm{opt}}q^{(2)}_{\mathrm{opt}}\big|}.
\end{equation}
For $\chi^{(1)}_{\mathrm{opt}}>0>\chi^{(2)}_{\mathrm{opt}}$, i.e., $(2f-1)\,q^{(1)}_{\mathrm{opt}}>0>(2f-1)\,q^{(2)}_{\mathrm{opt}}$, the squeezed and anti-squeezed quadratures are $\hat u \propto \sqrt{|\chi^{(2)}_{\mathrm{opt}}|}\,\hat x-\sqrt{|\chi^{(1)}_{\mathrm{opt}}|}\,\hat p$ and $\hat v \propto \sqrt{|\chi^{(2)}_{\mathrm{opt}}|}\,\hat x+\sqrt{|\chi^{(1)}_{\mathrm{opt}}|}\,\hat p$, which evolve as $e^{-\lambda t}$ and $e^{+\lambda t}$, respectively; for the opposite sign of $\chi^{(1)}_{\mathrm{opt}}$ their roles are interchanged. For $\chi^{(1)}_{\mathrm{opt}}=-\chi^{(2)}_{\mathrm{opt}}=\chi$, they reduce to $\hat u\propto\hat x-\hat p$ and $\hat v\propto\hat x+\hat p$, with $\lambda=2\chi J$.
For $|\chi^{(1)}_{\mathrm{opt}}|\neq|\chi^{(2)}_{\mathrm{opt}}|$, these directions are no longer orthogonal in the $(\hat x,\hat p)$ plane. However, the minimal variance still decreases asymptotically as $e^{-2\lambda t}$.
A static imbalance, therefore, changes the rate and the orientation of the squeezed quadrature, but not the squeezing mechanism.

\section{Discrete truncated Wigner method for spin-$f$ BECs}
\label{sec:dtwa}

The simulations of the full spinor Hamiltonian use the discrete truncated Wigner approximation (dTWA) for SU($D$) spins with $D=2f+1$~\cite{PhysRevA.110.063310, PhysRevResearch.3.043091, WURTZ2018341}. Each atom $j=1,\dots,N$ is described by the $D^2-1$ generalized Gell-Mann matrices $\Lambda_j^\sigma$, normalized as ${\rm Tr}(\Lambda_j^\sigma\Lambda_j^\mu)=\delta_{\sigma\mu}$, with $[\Lambda_j^\sigma,\Lambda_j^\mu]=i\sum_\nu f_{\sigma\mu\nu}\Lambda_j^\nu$. 
The canonical forms of the Gell-Mann matrices~\cite{Bertlmann_2008} are
\begin{enumerate}
    \item symmetric for $1\le \sigma \le D(D-1)/2$,
        \begin{equation}
            \Lambda_j^\sigma = \frac{1}{\sqrt{2}}(
            \vec{v}_\alpha \vec{v}^T_\beta + 
            \vec{v}_\beta \vec{v}^T_\alpha ),
            \quad 1 \leq \alpha < \beta \leq D,
            \label{eq:GGMS}
        \end{equation}
    \item antisymmetric for $D(D-1)/2< \sigma \le D(D-1)$,
        \begin{equation}
            \Lambda_j^\sigma = 
           \frac{1}{\sqrt{2}i}( \vec{v}_\alpha \vec{v}^T_\beta -\vec{v}_\beta \vec{v}^T_\alpha),
            \quad 1 \leq \alpha < \beta \leq D
            \label{eq:GGMA}
        \end{equation}
    \item diagonal for $D(D-1)< \sigma \le D^2-1$,
        \begin{equation}
            \begin{split}
                \Lambda_j^\sigma = \frac{1}{\sqrt{\gamma(\gamma+1)}}\left( \sum_{\alpha=1}^{\gamma} \vec{v}_\alpha \vec{v}^T_\alpha 
                - \gamma \vec{v}_{\gamma+1} \vec{v}^T_{\gamma +1} \right), \\ 1 \leq \gamma \leq D-1
            \end{split}
            \label{eq:GGMD}
        \end{equation}
        \item and the identity matrix $I$ for $\sigma =D^2$,
        \begin{equation}
            \Lambda_j^\sigma = \frac{1}{\sqrt{D}} I,
        \end{equation}
\end{enumerate}
where in the above expressions $\vec v_\alpha$ is a $ D$-dimensional unit vector of level $\alpha$, $\vec{v}_\alpha^T=(0,\cdots,\underbrace{1}_{\alpha},\cdots,0)$.

In practice, the basis is rotated so that three of its elements are proportional to the spin matrices $f_x,f_y,f_z$ to be consistent with the basis used in the full system Hamiltonian.

The state of atom $j$ is represented by a real vector $\vec\lambda_j$ with components $\lambda_j^\sigma$, the classical counterparts of $\hat\Lambda_j^\sigma$, through the phase-point operator is $\hat{\mathcal A}_j=\openone/D+\sum_\sigma\lambda_j^\sigma\hat\Lambda_j^\sigma$~\cite{WOOTTERS19871}.\\

\emph{Equations of motion.} 
The Hamiltonian is written in terms of the generators,
\begin{equation}
\hat H=\sum_j\sum_\sigma h_\sigma\hat\Lambda_j^\sigma+\frac12\sum_{i\ne j}\sum_{\sigma,\mu}v_{\sigma\mu}\hat\Lambda_i^\sigma\hat\Lambda_j^\mu+{\rm const},
\end{equation}
where $h_\sigma={\rm Tr}(\hat h\Lambda^\sigma)$ for the one-body light shift $\hat h$ and $v_{\sigma\mu}$ are the expansion coefficients of the two-body interaction $\sum_{\mathcal{F}} c_{\mathcal{F}}\hat{\mathcal P}_{\mathcal{F}}$, with $\hat{\mathcal P}_{\mathcal{F}}$ the projector onto pair spin ${\mathcal{F}}$. In the single-mode approximation all pairs interact equally. Replacing operators by $c$-numbers gives the classical Hamiltonian $H(\{\vec\lambda_j\})$, and
\begin{equation}
\hbar\,\frac{d\lambda_j^\sigma}{dt}=\sum_{\mu,\nu}f_{\sigma\mu\nu}\,\frac{\partial H}{\partial\lambda_j^\mu}\,\lambda_j^\nu .
\end{equation}
The interaction enters only through the collective variables $\sum_j\lambda_j^\mu$, so the cost is linear in $N$.

\emph{Sampling.} Quantum fluctuations enter through the initial conditions~\cite{PhysRevX.5.011022}. Each generator is diagonalized, $\Lambda^\sigma=\sum_\alpha a^\sigma_\alpha|x^\sigma_\alpha\rangle\langle x^\sigma_\alpha|$, and $\lambda_j^\sigma(0)$ is drawn independently from its eigenvalues $a_\alpha^\sigma$ with probabilities $p_\alpha^\sigma={\rm Tr}(\hat\rho_j|x_\alpha^\sigma\rangle\langle x_\alpha^\sigma|)$, where $\hat\rho_j$ is the single-atom state of the initial coherent spin state. Expectation values are averages over trajectories. The collective spin is $J_a=\sum_j\sum_\sigma{\rm Tr}(f_a\Lambda^\sigma)\lambda_j^\sigma$, and symmetrized second moments are obtained from the trajectory averages of $J_aJ_b$.\\

\emph{Parameters used in the dTWA. --}
All simulations use the dimensionless Hamiltonian $\hat H/c=\hat{H}_{\rm SMA}/c+\hat H_{\rm beam}/c$ with
\begin{equation}
\frac{\hat H_{\rm beam}}{c}=\frac{q_{\rm opt}}{c}\sum_{m,n}\hat a_m^\dagger\bigl[(f_z^2)_{mn}-(f_y^2)_{mn}\bigr]\hat a_n ,
\end{equation}
i.e., $q_{\rm opt}=q^{(1)}_{\rm opt}=-q^{(2)}_{\rm opt}$, and the ferromagnetic sign of the spin-exchange term. The interaction Hamiltonians are
\begin{align}
f=1:&\quad\frac{\hat H_{\rm SMA}}{c}=-\frac1{2N}\hat{ J}^2,\\
f=2:&\quad\frac{\hat H_{\rm SMA}}{c}=-\frac1{2N}\Bigl(\hat{ J}^2
+\frac{c_2}{|c_1|}\hat{\mathcal{A}}_{00}^\dagger \hat{\mathcal{A}}_{00}\Bigr),\\
{} &\quad{\rm with } \,\,\, \frac{c_2}{|c_1|}=-0.535,\nonumber \\
f=3:&\quad\frac{\hat H_{\rm SMA}}{c}=-\frac1{2N}\Bigl(\hat{ J}^2+\frac{c_2}{|c_1|}\hat{\mathcal{A}}_{00}^\dagger \hat{\mathcal{A}}_{00}+  \nonumber \\
{}& \quad + \frac{c_3}{|c_1|}\sum_{M=-2}^{2}\hat{\mathcal{A}}_{2M}^\dagger \hat{\mathcal{A}}_{2M}\Bigr),\\
{}& \quad {\rm with }\,\,\,\frac{c_2}{|c_1|}=-\frac{188}{45},\quad\frac{c_3}{|c_1|}=-\frac{80}9,\nonumber 
\end{align}
with ratios taken from the scattering lengths of $^{87}$Rb ($f=2$) and $^{52}$Cr ($f=3$)~\cite{kawaguchi2012}. Here $c_2$ and $c_3$ denote the coefficients of the singlet-pair and ${\mathcal{F}}=2$ pair terms in the notation of Ref.~\cite{kawaguchi2012}. Because the projected Hamiltonian depends on the interactions only through the conservation of the total spin, these terms do not affect the dynamics in the perturbative regime, as Fig.~\ref{fig:fig2} of the main text confirms.

In the case of $f=8$, the simulated Hamiltonian was taken as 
\begin{align}
f=8:&\quad\frac{\hat H_{\rm SMA}}{c}=-\frac1{2N}\hat{ J}^2,
\end{align}
because all the scattering lengths are unknown, up to our knowledge~\cite{Lecomte2025}.\\

\emph{Repository. --}
The program we used is available at the GitHub repository:  \\
https://github.com/kuba52/dtwa\_simulation

\begin{figure}
   
    \includegraphics[width=0.48\textwidth]{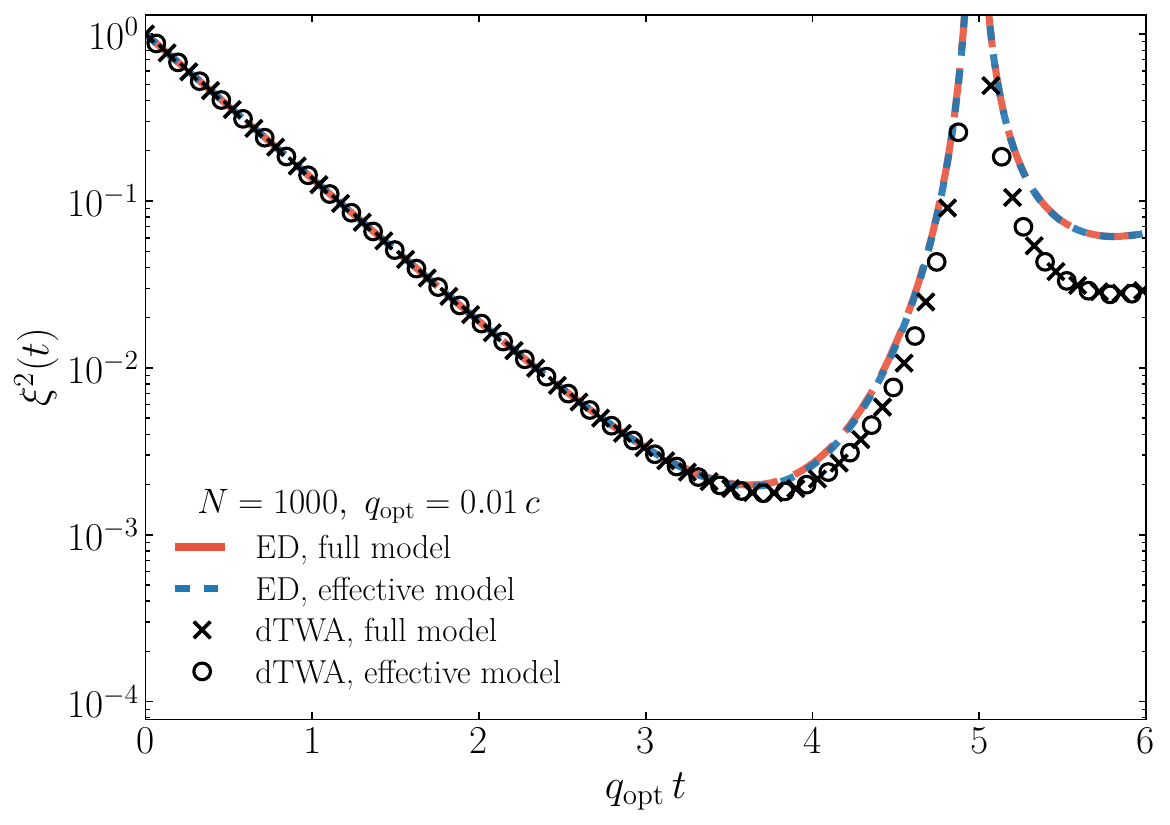}
    \caption{Benchmark of the discrete truncated Wigner approximation (dTWA, open markers) evolved with $10^6$ trajectories against exact numerics (lines) for a spin-$1$ condensate with $N=1000$ and $q_{\mathrm{opt}} = 0.01\,c$, initialized in the $+x$-polarized coherent spin state.}
    \label{benchdtwa}
\end{figure}

\emph{Benchmarks. --}
The dTWA was benchmarked against exact diagonalization of the full spinor Hamiltonian for small $N$. Typical benchmark is shown in Fig.~\ref{benchdtwa}.

\section{Mechanism beyond the perturbative regime}
\label{sec:beyond}

\begin{figure*}[]
    \centering
    \includegraphics[width=0.8\textwidth]{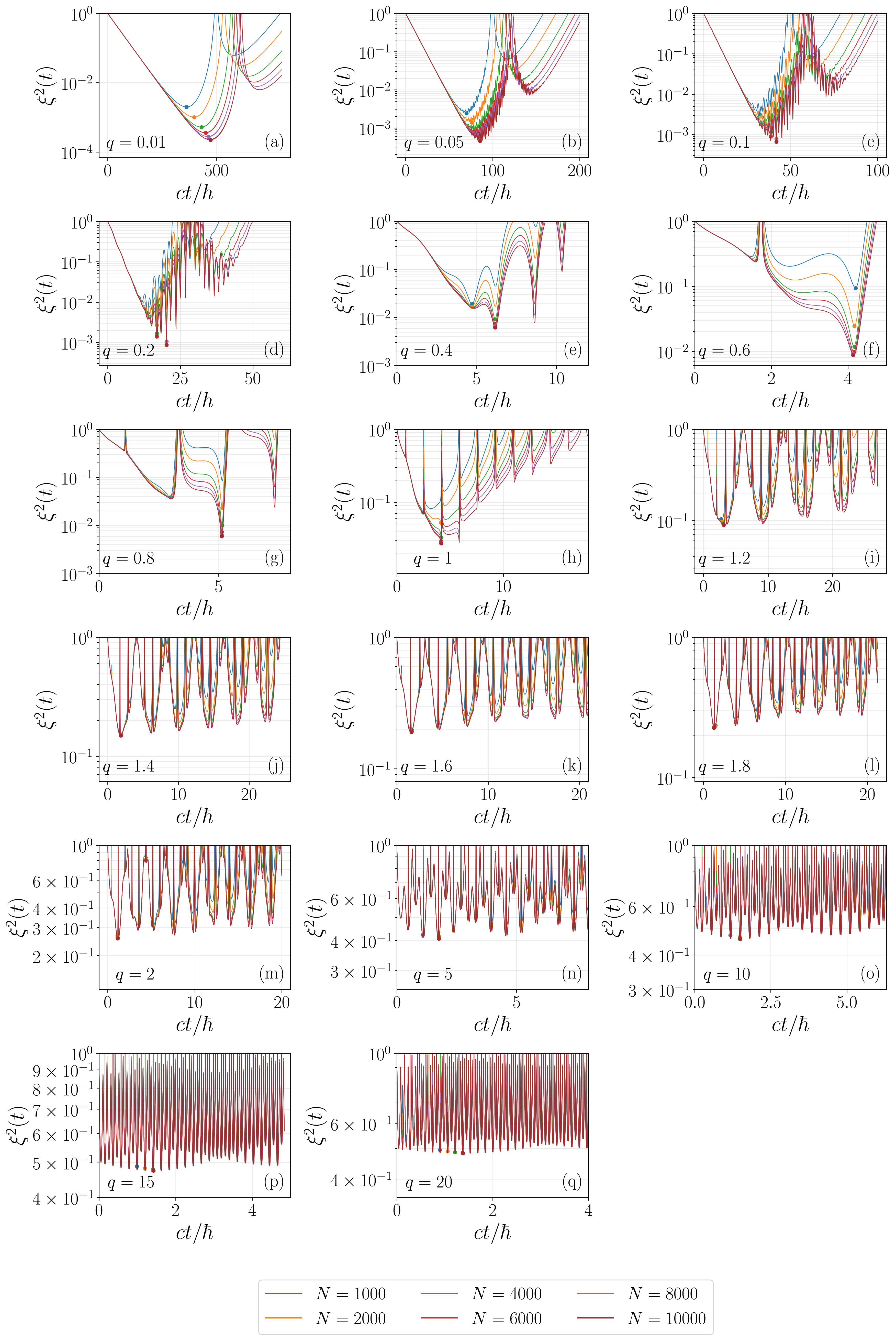}
    \caption{Exact spin squeezing dynamics for $f=1$, for the numbers of atoms $N$ given in the legend
    and the light shifts $q=q_{\rm opt}/c$ marked in the panels: regime (i), $q_{\rm opt}<q_1=c/2$,
    panels (a)--(e); regime (ii), $q_1<q_{\rm opt}\le q_2=2c$, panels (f)--(m); regime (iii),
    $q_{\rm opt}>q_2$, panels (n)--(q). Dots mark the minima, summarized in Fig.~\ref{fig:fig3} of the main text.}
    \label{fig:fig1}
\end{figure*}

The effective TACT model of the main text requires $|q_{\rm opt}|\ll\Delta E$. 
Here we follow the unitary dynamics of spin squeezing parameter driven by $\hat{H}_{\rm Exact}$ for $q_{\rm opt}$ up to and beyond the gap. Fig.~\ref{fig:fig1} shows $\xi^2(t)$ calculated numerically using the exact method of Sec.~\ref{exact}. 
The minima (best squeezing) are summarized in Fig.~\ref{fig:fig3} of the main text. 

We consider the balanced configuration with $\hat{H}_{\rm Exact}=-(c/2N)\hat{J}^2+q_{\rm opt}\sum_{m,m'}\hat a^\dagger_m(f_z^2-f_y^2)_{mm'}\hat a_{m'}$, and the coherent spin state along $x$ as the initial state. Three regimes appear. They are separated by two characteristic light shifts, $q_1$ and $q_2$, which follow from the mean-field dynamics and from the energy gap.

For large $N$, the system can be described by one spinor with components $\psi_m=\sqrt{\rho_m}\,e^{i\theta_m}$, $m=+1,0,-1$. Starting from the coherent state along $x$, $\rho_{+1}=\rho_{-1}=(1-\rho_0)/2$ at all times, and the state is fixed by the population $\rho_0$ and the spin-mixing phase $\varphi=\theta_{+1}+\theta_{-1}-2\theta_0$. These obey the spin-mixing equations of a spin-1 condensate with a ferromagnetic interaction $c$ in an effective quadratic Zeeman field $2q_{\rm opt}$~\cite{law1998,Zhang2005}, which are solved exactly by the Jacobi elliptic functions ${\rm sn}(u\,|\,m)$, ${\rm cn}(u\,|\,m)$, and ${\rm dn}(u\,|\,m)$ with parameter $m$~\cite{Zhang2005,NIST_DLMF}. We use $\tau=ct$ and $\kappa=2q_{\rm opt}/c$.

The length of the collective spin can be approximated by mean-field as, $\langle\hat J_x\rangle=Ns_x(t)$, with
\begin{equation}
s_x(t)=2\sqrt{\rho_0(1-\rho_0)}\,\cos(\varphi/2).
\label{eq:sx}
\end{equation}
For $\kappa<1$,
\begin{align}
&\rho_0=\frac12+\frac\kappa2\,{\rm sn}^2,\nonumber\\
&2\sqrt{\rho_0(1-\rho_0)}\,\Big(\cos\frac\varphi2,\ \sin\frac\varphi2\Big)=\big({\rm dn},\ -\kappa\,{\rm sn}\,{\rm cn}\big),
\label{eq:mf1}
\end{align}
with arguments $(\tau\,|\,\kappa^2)$, and for $\kappa>1$,
\begin{align}
&\rho_0=\frac12+\frac1{2\kappa}\,{\rm sn}^2,\nonumber\\
&2\sqrt{\rho_0(1-\rho_0)}\,\Big(\cos\frac\varphi2,\ \sin\frac\varphi2\Big)=\big({\rm cn},\ -{\rm sn}\,{\rm dn}\big),
\label{eq:mf2}
\end{align}
with arguments $(\kappa\tau\,|\,\kappa^{-2})$. For $\kappa<1$, $s_x={\rm dn}(\tau\,|\,\kappa^2)$ breathes between $1$ and $\sqrt{1-\kappa^2}$ and stays positive, while the phase oscillates around $\varphi=0$. For $\kappa>1$, $s_x={\rm cn}(\kappa\tau\,|\,\kappa^{-2})$ changes sign, and the phase runs. The two behaviors are separated by the first characteristic value
\begin{equation}
q_1=\frac c2=\frac{\Delta E}4 .
\label{eq:q1}
\end{equation}
Physically, the light shift transfers atoms into $m=0$ and thereby shortens the spin, while the ferromagnetic interaction, which favors the maximal spin length, pulls it back. For $q_{\rm opt}<q_1$ the interaction wins, and the spin only breathes around the $x$ axis. For $q_{\rm opt}>q_1$ the light wins: the condensate is driven through a polar state with zero spin, and the spin reverses at
\begin{equation}
t_n=(2n-1)\,\frac{K(\kappa^{-2})}{2q_{\rm opt}},\qquad n=1,2,\dots,
\label{eq:tn}
\end{equation}
where $K(m)$ is the complete elliptic integral of the first kind~\cite{NIST_DLMF}.

Finally, the energy gap $\Delta E$ sets the second characteristic value,
\begin{equation}
q_2=\Delta E=2c .
\label{eq:q2}
\end{equation}
Below $q_2$, the light-driven mean field creates pairs of atoms in the empty mode transverse to the spin and amplifies the fluctuations parametrically; above $q_2$, they remain bounded. Together with $q_1$, it divides the dynamics into three regimes.

\emph{Regime (i): $q_{\rm opt}<q_1$, optical TACT.}\\
The spin only breathes,
\begin{equation}
s_x(t)={\rm dn}(ct\,|\,\kappa^2)\simeq1-\frac{\kappa^2}2\sin^2(ct),
\label{eq:sx_reg1}
\end{equation}
with the small amplitude $\kappa^2/2$ at the frequency $2c\simeq\Delta E$. This breathing is the virtual admixture of the multiplet $J=N-2$. The fluctuations grow at the TACT rate $2\chi J$, so the Holstein-Primakoff solution of Sec.~\ref{sec:tact} applies, with the spin length taken from the mean field,
\begin{equation}
\xi^2(t)\simeq\frac{e^{-4\chi Jt}}{\big[s_x(t)-\sinh^2(2\chi Jt)/N\big]^2}.
\label{eq:xi_reg1}
\end{equation}
For $s_x\to1$ this is Eq.~\eqref{eq:xi_lin} with $J=N$. The best time therefore grows logarithmically with $N$, $t_{\rm best}\simeq\ln N/(4\chi J)$, and the best squeezing has the Heisenberg scaling of TACT, $\xi^2_{\rm best}\simeq2/N$ [Eq.~\eqref{eq:ideal_lin}]. As $q_{\rm opt}$ approaches $q_1$, the breathing becomes of order one, and $s_x$ drops to $\sqrt{1-\kappa^2}$ during each breathing period.

\emph{Regime (ii): $q_1<q_{\rm opt}<q_2$, collapse at the zero crossings.} \\
The fluctuations still grow but the mean spin reverses at the times $t_n$, Eq.~\eqref{eq:tn}. Between the crossings, the squeezing follows the fluctuations around the oscillating mean field and improves on average by a constant factor per period $T=K(\kappa^{-2})/q_{\rm opt}$, independently of $N$. 
The best squeezing is therefore reached just before the first crossing $t_{n^*}$ that is not survived,
\begin{equation}
t_{\rm best}\lesssim t_{n^*},
\label{eq:best_reg2}
\end{equation}
and $\xi^2_{\rm best}$ is the value of $\xi^2$ just before this crossing. The number $n^*$ increases by one only when $N$ grows by the factor by which the anti-squeezed variance increases during one period. The best time is thus pinned to the crossing times instead of growing as $\ln N$, and $\xi^2_{\rm best}$ is independent of $N$ over wide ranges of $N$, decreasing in steps when $N$ passes these thresholds. This step structure explains the nearly $N$-independent best squeezing of order $10^{-2}$ at large $N$ in Fig.~\ref{fig:fig3} of the main text.

\emph{Regime (iii): $q_{\rm opt}>q_2$, bounded squeezing.} \\
The coupling to light is strong and dynamics is dominated by it. The state again passes through a polar state at each $t_n$, but, since the fluctuations stay small, it does so almost coherently. The best squeezing is reached at the first broad minimum of $\xi^2(t)$, after one or two crossings, and it degrades as $q_{\rm opt}$ increases. For $q_{\rm opt}\gg c$, the interaction is negligible on the time scale $1/q_{\rm opt}$, and the atoms evolve independently: $s_x=\cos2 q_{\rm opt}t$ and
\begin{equation}
\xi^2(t)=\frac{1}{1+|\sin2 q_{\rm opt} t|}\ \ge\ \frac12 .
\label{eq:xi_indep}
\end{equation}
The remaining squeezing is the single-atom squeezing of a product state. In contrast to the single-beam coupling with $f=1$, where squeezing reappears stroboscopically beyond the perturbative regime~\cite{giovanoudis2026}, no such revivals occur here.

Fig.~\ref{fig:fig1} demonstrates these three regimes in panels (a)--(e), (f)--(m), and (n)--(q), respectively. In each regime the oscillations of $\xi^2(t)$ have a different origin.

\section{Collective dephasing}
\label{sec:deph}

Let $\hat H(t)=\hat H^{(0)}+\hbar\zeta_\sigma(t)\hat A_\sigma$, where $\hat H^{(0)} = \chi (\hat J_z^2 -\hat J_y^2)$, and where $\zeta_\sigma(t)$ is a zero-mean Gaussian white noise, $\langle\zeta_\sigma(t)\rangle=0$ and
$\langle\zeta_\sigma(t)\zeta_\sigma(t')\rangle=2\Lambda_\sigma \delta(t-t')$, as appropriate for the white-noise limit of a physical noise
with finite correlation time~\cite{WongZakai1965,vanKampen2007}. The density operator evolves according to the Lindblad equation
\begin{equation}
\dot{\hat\rho}=-\frac i\hbar[\hat H^{(0)},\hat\rho]-\Lambda_\sigma[\hat A_\sigma,[\hat A_\sigma,\hat\rho]] ,
\label{eq:ME}
\end{equation}
and it is the Gaussian average of the stochastic evolution~\cite{Szankowski2023} for the white-noise autocorrelation $2\Lambda_\sigma\delta(t-t')$. The symmetric limit assigns half of the $\delta$-function weight to the boundary of the time-ordered integral, which gives the rate $\Lambda_\sigma$, as shown explicitly in Ref.~\cite{Dutta2025}.
Eq.~\eqref{eq:ME} contains the single Hermitian jump operator
$\sqrt{2\Lambda_\sigma}\,\hat A_\sigma$. Expectation values obey
\begin{equation}
\frac{d}{dt}\langle\hat O\rangle=\frac i\hbar\langle[\hat H^{(0)},\hat O]\rangle-\Lambda_\sigma\langle[\hat A_\sigma,[\hat A_\sigma,\hat O]]\rangle .
\label{eq:adj}
\end{equation}

In what follows, we consider three noise channels, distinguished by the
operator $\hat A_\sigma$ to which the fluctuating field couples.

\subsection{Channel A: common intensity noise}

In channel A, we consider $\hat A_A=\hat H^{(0)}/(\hbar\chi)$, so that
$\hat H(t)=\hat H^{(0)}\left[1+\zeta_A(t)/\chi\right]$. Since $\hat H(t)$ commutes
with itself at different times, no time ordering is needed, and the evolution
operator is
\begin{equation}
    \hat U = e^{-\frac{i}{\hbar}\int_0^t dt'\, \hat H(t')}
    = e^{-\frac{i}{\hbar}\hat H^{(0)}\left[t + \Theta(t)/\chi\right]},
\end{equation}
with $\Theta(t) = \int_0^t dt'\, \zeta_A(t')$. The process $\Theta(t)$ is a Wiener
process with zero mean and
\begin{equation}
    \langle \Theta(t_1) \Theta(t_2) \rangle = 2 \Lambda_A \min(t_1,t_2),
    \qquad \langle \Theta^2(t) \rangle = 2\Lambda_A t .
\end{equation}
Because $\hat U$ depends on the noise only through $\Theta(t)$, the noise acts as a
random shift of the effective evolution time, and expectation values are obtained
by a Gaussian average over $\Theta$,
\begin{equation}
    \langle \hat O (t)\rangle_A = \int d\Theta\,
    \frac{e^{- \Theta^2 /(2 s^2)}}{\sqrt{2 \pi s^2}}\,
    \langle \hat O  \rangle_{t+\Theta/\chi},
\end{equation}
where $s^2 = 2 \Lambda_A t$ and $\langle \hat O\rangle_{t'}$ denotes the noiseless
expectation value at time $t'$. Using
$\langle \hat u^2\rangle_{t'}=\tfrac J2 e^{-4\chi J t'}$ and
$\langle \hat v^2\rangle_{t'}=\tfrac J2 e^{4\chi J t'}$, we find
$\langle \hat u^2\rangle_A=\tfrac J2 e^{-4\chi J t+(4J)^2\Lambda_A t}$ and
$\langle \hat v^2\rangle_A=\tfrac J2 e^{4\chi J t+(4J)^2\Lambda_A t}$. Therefore,
\begin{equation}
    \langle \hat J_x \rangle_A \simeq J - \frac 12 e^{(4J)^2 \Lambda_A t} \cosh (4 \chi J t) + \frac12,
\end{equation}
and
\begin{equation}
    \xi^2_A = \frac{e^{-4 \chi J t + (4 J)^2 \Lambda_A t}}{ \left[ 1- \frac{1}{4J} \left(
    e^{4 \chi J t + (4 J)^2 \Lambda_A t}  + e^{-4 \chi J t + (4 J)^2 \Lambda_A t} -2 \right)\right]^2}.
\end{equation}

Within the range of validity of the HP mapping, the time close to the best squeezing time is, therefore,
$\chi t_{\eta_A} \simeq \ln (4 \eta_{A} J)/[4 J (1+ 2\gamma_A)]$, which leads to
\begin{equation}
\xi^2 _{\eta_A}\simeq
\frac{1}{(1-\eta_A)^2(4 \eta_A J)^{1- d_A}} ,
\label{eq:chA_SM}
\end{equation}
where $d_A = 4 \gamma_A/(1+2 \gamma_A)$ with $\gamma_A=2J\Lambda_A/\chi$.
The noise thus reduces the scaling exponent of the squeezing with $J$ from $1$ to
$1-d_A$. Squeezing is possible only for $\gamma_A<1/2$, i.e., $\Lambda_A<\chi/(4J)$; for
$\gamma_A\geq 1/2$, the numerator of $\xi^2_A$, $e^{-4\chi J t(1-2\gamma_A)}$, no longer
decreases in time and $\xi^2_A\geq1$. 
Since, $\gamma_A=2J\Lambda_A/\chi$ and $\chi J$ is independent of $J$, the condition $\gamma_A<1/2$, i.e. $\Lambda /\chi^2 <1/(4 \chi J)$, is independent of $J$ for fixed relative intensity noise.

\begin{figure}
   
    \includegraphics[width=0.48\textwidth]{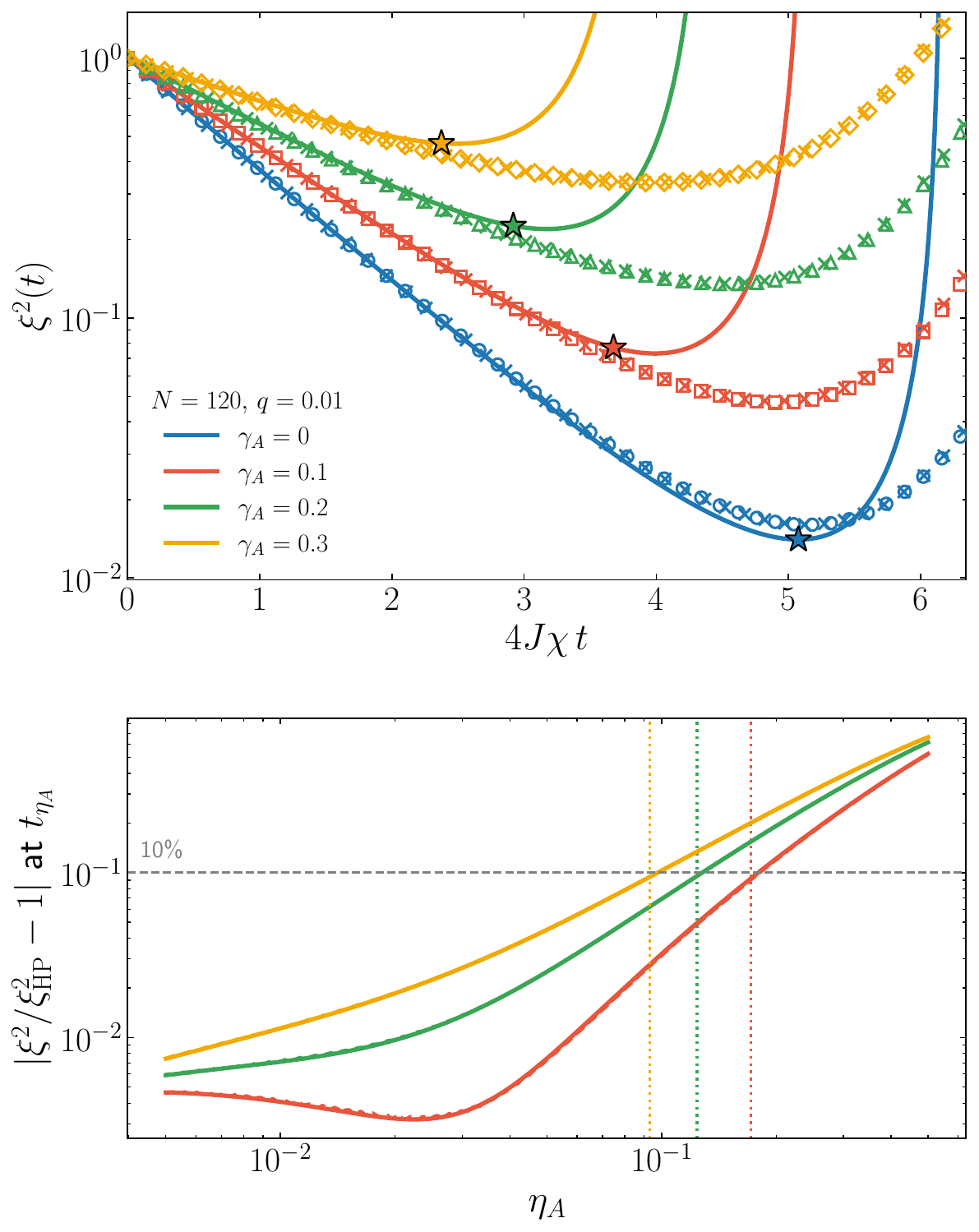}
    \caption{Upper panel: $\xi^2(t)$ versus rescaled time $4J\chi t$, comparing the analytical HP curves (solid colored lines), effective-model numerical results (open markers), exact-model results (crosses), and HP values at the selected depletion thresholds $\eta_A$ (starred markers). Lower panel: Relative deviation $\vert{}\xi^2_{\text{num}}/\xi^2_{\text{HP}} - 1\vert{}$ at time $t_{\eta_A}$ as a function of $\eta_A$ for both the effective (solid lines) and exact (dashed lines) numerical models, together with the tolerance threshold (horizontal dashed line) and selected $\eta_A$ values (vertical dotted lines) }
    \label{ChannAHp}
\end{figure}

Fig.~\ref{ChannAHp} tests these predictions against the numerical solution of the master equation~\eqref{eq:ME} for $N=J=120$, $q_{\rm opt}=0.01c$. The effective model (open markers) and the exact spin-1 model (crosses) coincide for all $\gamma_A$, so at this light shift the noisy dynamics is fully described by TACT within the maximal-spin manifold.

The upper panel shows that the noise slows the squeezing and makes it shallower. At early times, $\xi^2$ decreases as $e^{-4\chi Jt(1-2\gamma_A)}$, and the HP curves agree with the numerical results up to the time $t_{\eta_A}$ (stars). After $t_{\eta_A}$ the HP curves turn up sharply, whereas the numerical $\xi^2$ keeps decreasing and reaches a deeper minimum at a later time.
The lower panel quantifies the validity of the HP description. The relative deviation $|\xi^2_{\rm num}/\xi^2_{\rm HP}-1|$ at $t_{\eta_A}$ grows with $\eta_A$. We choose the level of error to $10\%$ and the corresponding values of $\eta_A$ in the upper panel and in Fig.~\ref{fig:3}(A) of the main text.

\subsection{Channel B: Noise parallel to the mean spin} 

In channel B, we have $\hat A_B = \hat J_x$. Since $\hat J_x \simeq J-\hat n$ and the
constant drops out of the commutators, Eq.~\eqref{eq:adj} becomes
\begin{equation}
\frac{d}{dt}\langle\hat O\rangle=\frac i\hbar\langle[\hat H^{(0)},\hat O]\rangle
-\Lambda_B\langle[ \hat n,[\hat n,\hat O]]\rangle .
\end{equation}
Using $[\hat n,\hat u]=-i\hat v$ and $[\hat n,\hat v]=i\hat u$, the second moments
$\langle\hat u^2\rangle$, $\langle\hat v^2\rangle$, and
$\langle\hat u\hat v+\hat v\hat u\rangle$ form a closed set. In terms of the
dimensionless time $\tau = 4 \chi J t$ and $\gamma_B = \Lambda_B/(2 \chi J)$, they obey
\begin{align}
    &\frac{d}{d\tau}\langle \hat u^2 \rangle = -(1+\gamma_B)\langle \hat u^2\rangle
    + \gamma_B \langle \hat v^2\rangle, \\
    &\frac{d}{d\tau}\langle \hat v^2 \rangle = (1-\gamma_B)\langle \hat v^2 \rangle
    + \gamma_B \langle \hat u^2\rangle, \\
    &\frac{d}{d\tau}\langle \hat u\hat v+\hat v\hat u \rangle =
    -2\gamma_B\langle \hat u\hat v+\hat v\hat u \rangle .
\end{align}
The random rotations about $\hat J_x$ transfer fluctuations from the anti-squeezed
quadrature $\hat v$ into the squeezed one $\hat u$. Since
$\langle \hat u\hat v+\hat v\hat u\rangle=0$ initially, the covariance vanishes at
all times, and $\hat u$ remains the direction of minimal variance. With the initial
conditions $\langle\hat u^2(0)\rangle=\langle\hat v^2(0)\rangle=J/2$, the solution is
\begin{align}
    \frac{2 \langle \hat u^2\rangle}{J} &= \frac{\delta +1 - \gamma_B}{2 \delta}\,e^{\lambda_- \tau}
    + \frac{\delta -1 + \gamma_B}{2 \delta}\,e^{\lambda_+ \tau},\\
    \frac{2 \langle \hat v^2\rangle}{J} &= \frac{\delta +1 + \gamma_B}{2 \delta}\,e^{\lambda_+ \tau}
    + \frac{\delta -1 - \gamma_B}{2 \delta}\,e^{\lambda_- \tau},
\end{align}
where $\delta = \sqrt{\gamma_B^2 + 1}$ and $\lambda_{\pm} = -\gamma_B \pm \delta$.
For $\gamma_B=0$, the noiseless result is recovered.

Although the noise commutes with $\hat J_x$ and therefore does not deplete the mean
spin directly, $[\hat n,[\hat n,\hat n]]=0$, it modifies $\langle\hat J_x\rangle$
through its effect on the quadratures:
\begin{equation}
    \langle \hat J_x \rangle_B \simeq J+\frac12-\frac{1}{4\delta}
    \left[(\delta+\gamma_B)\,e^{\lambda_+\tau}+(\delta-\gamma_B)\,e^{\lambda_-\tau}\right].
\end{equation}
To leading
order in $J$ gives
$\chi t_{\eta_B} \simeq \ln[4\eta_B J\delta/(\delta+\gamma_B)]/[4J(\delta-\gamma_B)]$
and 
\begin{align}
\xi^2_{\eta_B}
\simeq
\frac{1}{2\delta (1-\eta_B)^2}
&\left[(\delta+1-\gamma_B)\left(\frac{4\eta_B J\delta}{\delta+\gamma_B}\right)^{-\frac{\delta+\gamma_B}{\delta-\gamma_B}}
\right.\nonumber \\
& \left.  + (\delta-1+\gamma_B)\,\frac{4\eta_B J\delta}{\delta+\gamma_B}\right].
\label{eq:chB}
\end{align}
The first term describes the power law for spin squeezing, and the second term is the noise floor
due to the leakage of the anti-squeezed fluctuations into $\hat u$. For fixed
$\gamma_B$, which for $\chi^{(1,2)}_{\mathrm{opt}}\propto 1/(2J-1)$ is independent of $J$,
the floor grows linearly with $J$. The power-law scaling
$\xi^2_{\eta_B}\propto(4\eta_B J)^{-(\delta+\gamma_B)/(\delta-\gamma_B)}$ therefore
holds only for $4\eta_B J\ll\sqrt{2/\gamma_B}$, and the squeezing is optimal at
\begin{align}
    4 J^* \eta_B & =\frac{\delta+\gamma_B}{\delta}\left[
    \frac{(\delta+\gamma_B)(\delta+1-\gamma_B)}{(\delta-\gamma_B)(\delta-1+\gamma_B)}
    \right]^{(\delta-\gamma_B)/(2\delta)}\nonumber \\
   & \simeq\sqrt{\frac{2}{\gamma_B}},
\end{align}
where the last expression holds for $\gamma_B\ll1$ and gives the squeezing
$\xi^*{}^2_{\eta_B}\simeq\sqrt{2\gamma_B}/(1-\eta_B)^2$. 

\begin{figure}
   
    \includegraphics[width=0.48\textwidth]{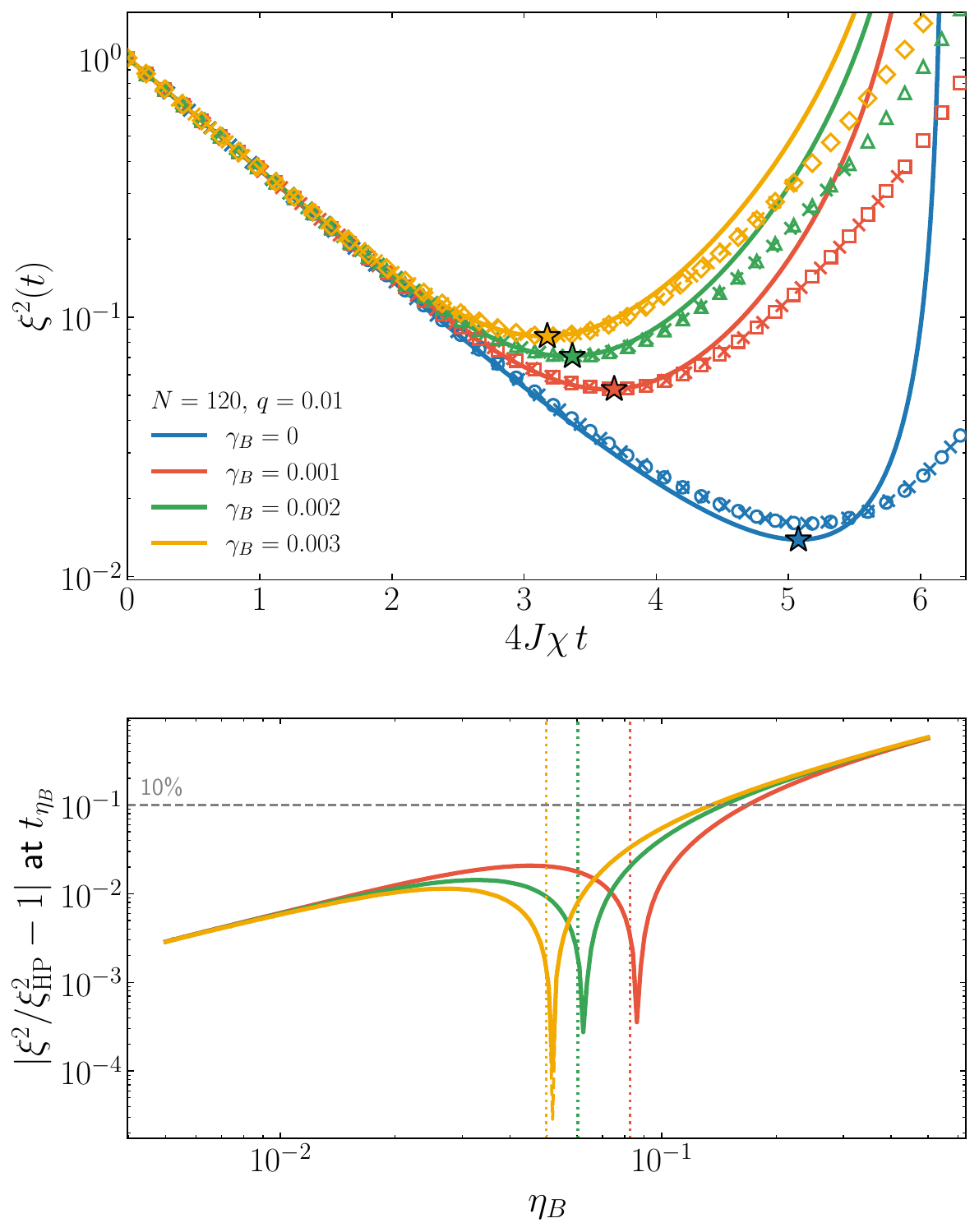}
    \caption{Upper panel: $\xi^2(t)$ versus rescaled time $4J\chi t$, showing the analytical HP curves (solid colored lines), effective-model numerical data (open markers), exact-model data (crosses), and HP points at the selected depletion thresholds $\eta_B$ (starred markers). Lower panel: Relative error $\vert{}\xi^2_{\text{num}}/\xi^2_{\text{HP}} - 1\vert{}$ at time $t_{\eta_B}$ versus $\eta_B$ for both the effective (solid lines) and exact (dashed lines) simulations, alongside the error tolerance (horizontal dashed line) and selected $\eta_B$ cutoffs (vertical dotted lines) }
    \label{ChannBHp}
\end{figure}

Fig.~\ref{ChannBHp} compares Eq.~\eqref{eq:chB} with the numerical solution of the master equation~\eqref{eq:ME} for $N=J=120$, $q_{\rm opt}=0.01c$. In contrast to channel A, the HP result captures the noisy minimum and the stars lie on the numerical minima.

\subsection{Channel C: Noise perpendicular to the mean spin}

In channel C, we have $\hat A_C = \hat J_z\simeq\sqrt J\,\hat p$, so that the noise
term in Eq.~\eqref{eq:adj} becomes $-\Lambda_C J\langle[\hat p,[\hat p,\hat O]]\rangle$.
It generates random displacements along $\hat x$, which add the same amount of noise
to both quadratures. In terms of the dimensionless time $\tau=4\chi Jt$ and $\gamma_C=\Lambda_C/(2\chi J)$, the
second moments obey
\begin{align}
    &\frac{d}{d\tau}\langle \hat u^2 \rangle = -\langle \hat u^2\rangle + \frac{\gamma_C J^2}{2}, \\
    &\frac{d}{d\tau}\langle \hat v^2 \rangle = \langle \hat v^2 \rangle + \frac{\gamma_C J^2}{2}, \\
    &\frac{d}{d\tau}\langle \hat u\hat v+\hat v\hat u \rangle = \gamma_C J^2 .
\end{align}
where the Hamiltonian part of the last equation vanishes. With the initial conditions
$\langle\hat u^2(0)\rangle=\langle\hat v^2(0)\rangle=J/2$ and $\langle\hat u\hat v+\hat v\hat u\rangle=0$, the solution is
\begin{align}
    &\frac{2\langle \hat u^2\rangle}{J} = \gamma_C J + \left(1-\gamma_C J\right)e^{-\tau} , \\
    &\frac{2\langle \hat v^2\rangle}{J} = \left(1+\gamma_C J\right)e^{\tau} - \gamma_C J, \\
    &\frac{\langle \hat u\hat v+\hat v\hat u \rangle}{J} = \gamma_C J\,\tau .
\end{align}
The mean spin follows from $\langle\hat J_x\rangle\simeq J-\langle\hat a^\dagger\hat a\rangle$, with $\langle\hat a^\dagger\hat a\rangle=(\langle\hat u^2\rangle+\langle\hat v^2\rangle)/(2J)-1/2$, as
\begin{equation}
     \langle \hat J_x \rangle_C \simeq J - \frac{1}{2} \left[ \cosh (4 \chi J t)  - 1\right] - \frac{\gamma_C J}{2} \sinh(4\chi Jt),
\end{equation}
which does not depend on the covariance. Within the range of validity of the HP mapping, the time close to the best squeezing time is, therefore, $\chi t_{\eta_C}\simeq\ln[4\eta_CJ/(1+\gamma_CJ)]/(4J)$, i.e., $T_{\eta_C}\equiv4\chi Jt_{\eta_C}\simeq\ln[4\eta_CJ/(1+\gamma_CJ)]$.

\begin{figure}
    \includegraphics[width=0.48\textwidth]{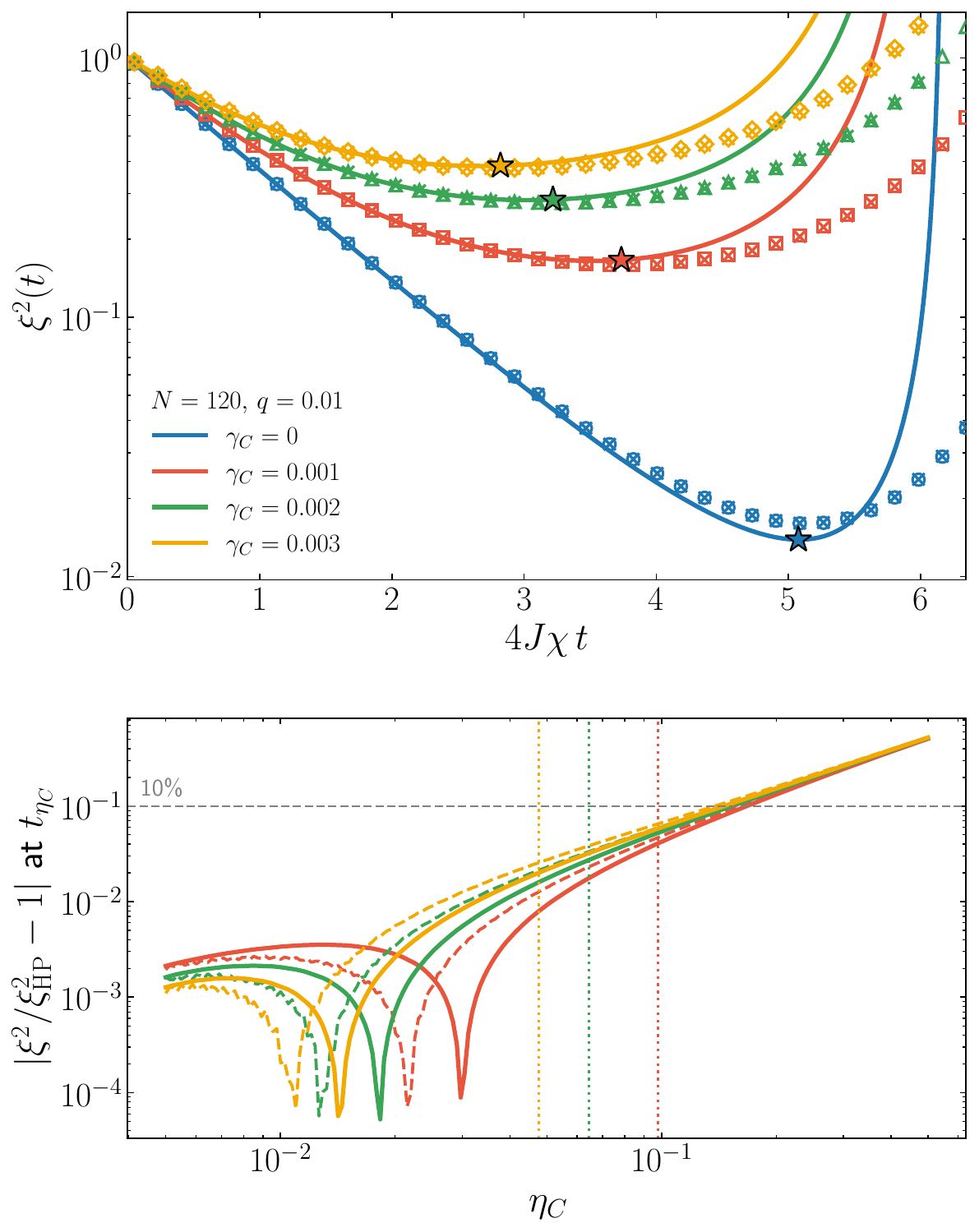}
    \caption{Upper panel: $\xi^2(t)$ versus rescaled time $4J\chi t$, comparing the analytical HP curves including the covariance,
    Eq.~\eqref{eq:chC_full} (solid colored lines), the effective model (open markers), the exact model (crosses), and the HP values
    at the selected depletion thresholds $\eta_C$ (stars). Lower panel: relative deviation $|\xi^2_{\rm num}/\xi^2_{\rm HP}-1|$ at
    $t_{\eta_C}$ versus $\eta_C$ for the effective (solid) and exact (dashed) numerics, with the $10\%$ tolerance (horizontal dashed line)
    and the selected $\eta_C$ (vertical dotted lines), close to the covariance-free optimum $\eta_{\rm best}\simeq1/(2\sqrt{2\gamma_C}\,J)$}.
    \label{ChannCHp}
\end{figure}

Because $\langle\hat u\hat v+\hat v\hat u\rangle\neq0$, $\hat u$ and $\hat v$ are no longer the principal axes. The minimal variance perpendicular to the mean spin is
\begin{align}
(\Delta\hat J_\perp)^2_{\min}={}&\tfrac12\left(\langle\hat u^2\rangle+\langle\hat v^2\rangle\right)\nonumber\\
&-\tfrac12\sqrt{\left(\langle\hat v^2\rangle-\langle\hat u^2\rangle\right)^2+\langle\hat u\hat v+\hat v\hat u\rangle^2},
\end{align}
and the squeezing parameter is
\begin{equation}
\xi^2_C=\frac{2J\,(\Delta\hat J_\perp)^2_{\min}}{\langle\hat J_x\rangle_C^2},
\label{eq:chC_full}
\end{equation}
which is the HP curve plotted in Fig.~\ref{ChannCHp}. For $\langle\hat v^2\rangle\gg\langle\hat u^2\rangle$, $(\Delta\hat J_\perp)^2_{\min}\simeq\langle\hat u^2\rangle-\langle\hat u\hat v+\hat v\hat u\rangle^2/(4\langle\hat v^2\rangle)$. At $t_{\eta_C}$, $2\langle\hat v^2\rangle/J\simeq4\eta_CJ$ and $\langle\hat J_x\rangle_C\simeq J(1-\eta_C)$, which gives
\begin{equation}
\xi^2_{\eta_C}\simeq\frac{1}{(1-\eta_C)^2}
\left[\gamma_C J+\frac{1-(\gamma_C J)^2\,(1+T_{\eta_C}^2}){4\eta_CJ}\right].
\label{eq:chC_SM}
\end{equation}
The covariance lowers the squeezing parameter by the relative amount $R\simeq\gamma_C T_{\eta_C}^2/(4\eta_C)$ at $t_{\eta_C}$ (for a floor-dominated squeezed variance, $\gamma_CJ\gg1/(4\eta_CJ)$)
and $R\simeq\gamma_C^{3/2}J(4\chi Jt_{\rm best})^2/\sqrt2$ at the best squeezing (using the covariance-free optimum
$\eta_{\rm best}\simeq1/(2\sqrt{2\gamma_C}\,J)$); it is therefore small for weak noise but grows with the noise strength and with $J$.
The HP result contains the direct decay of $\langle\hat J_x\rangle$ under dephasing, $\propto e^{-\Lambda_C t}$, to first order in $\Lambda_C t$; higher orders are negligible here.
In channels A and B the covariance vanishes identically.

Therefore, $\xi^2_{\eta_C}<1$ requires $\gamma_C J<1$, i.e., $\Lambda_C<2\chi$. The first term in Eq.~\eqref{eq:chC_SM} is a noise floor.
Since $\chi J\simeq(2f-1)q_{\rm opt}/2$ does not depend on $J$, fixed $\gamma_C$ means fixed $\Lambda_C$, and the floor
$\gamma_CJ$ grows linearly with $J$. The power-law scaling $\xi^2_{\eta_C}\propto(4\eta_CJ)^{-1}$ therefore holds only for $J\ll J^*$, where
\begin{equation}
    J^* = \frac{1}{\sqrt{\gamma_C(4\eta_C-\gamma_C)}}\simeq\frac{1}{2\sqrt{\eta_C\gamma_C}}
\end{equation}
is the optimal value of $J$, giving the minimal squeezing
$\xi^*{}^2_{\eta_C}=\sqrt{\gamma_C(4\eta_C-\gamma_C)}/[2\eta_C(1-\eta_C)^2]\simeq\sqrt{\gamma_C/\eta_C}/(1-\eta_C)^2$
(obtained from the first and last terms of Eq.~\eqref{eq:chC_SM}). 

Fig.~\ref{ChannCHp} compares the HP prediction, Eq.~\eqref{eq:chC_full}, with the numerical solution of the master equation~\eqref{eq:ME}
for $N=J=120$ and $q_{\rm opt}=0.01c$. The HP curves follow the numerical results up to $t_{\eta_C}$ (stars).

\section{Numerical solution of the Lindblad equation}
\label{sec:lindblad}

To verify the Holstein-Primakoff (HP) predictions of Sec.~\ref{sec:deph}, we integrate the master equation~\eqref{eq:ME} numerically, both for the effective model $\hat H^{(0)}=\chi(\hat J_z^2-\hat J_y^2)$ in the maximal-spin manifold $J=N$ and for the full spin-1 Hamiltonian, with $\hat H^{(0)}$ replaced by $\hat H_{\rm Exact}$. We set $\hbar=1$ and work in units of $c$, so that
\begin{equation}
\hat H_{\rm Exact}=-\frac{1}{2N}\hat{ J}^2+q_{\rm opt}\sum_{m,m'}\hat a^\dagger_m(f_z^2-f_y^2)_{mm'}\hat a_{m'}
\label{eq:Hexact_lind}
\end{equation}
where $\chi=q_{\rm opt}/(2N-1)$. The initial state is the coherent spin state along $+x$, and Figs.~\ref{ChannAHp}--\ref{ChannCHp} use $N=120$ and $q_{\rm opt}=0.01c$.

The noise operators and strengths are those of Sec.~\ref{sec:deph}: $\hat A_A=\hat H^{(0)}/\chi$ with $\gamma_A=2J\Lambda_A/\chi$, $\hat A_B=\hat J_x$ with $\gamma_B=\Lambda_B/(2\chi J)$, and $\hat A_C=\hat J_z$ with $\gamma_C=\Lambda_C/(2\chi J)$. For channel A, we equivalently use $\widetilde A_A=\hat H^{(0)}$ with the rescaled rate $\widetilde\Lambda_A=\Lambda_A/\chi^2$; in the exact calculation, $\widetilde A_A$ is written in terms of the collective spin operators and extended to the full Fock space. Unlike the noiseless calculations of Sec.~\ref{exact}, which propagate a state vector, the noisy calculations require density-matrix evolution, increasing the number of dynamical variables from $d$ to $d^2$. We therefore use channel-dependent symmetries to reduce the Hilbert-space dimension and choose representations in which the dephasing maps can be evaluated analytically:

\begin{itemize}

\item \textbf{Channel A:}
In the effective model, the noise operator is proportional to $\hat H^{(0)}$, and the Lindblad evolution is evaluated directly in the eigenbasis of $\hat H^{(0)}$. In the exact Fock-space calculation, we restrict the dynamics to the even-$n_x$ sector, which is invariant under both $\hat H_{\mathrm{Exact}}$ and the noise operator, and transform into the eigenbasis of $\widetilde A_A$, where the dephasing map becomes a direct entrywise damping.

\item \textbf{Channel B:}
Both $\hat H_{\mathrm{Exact}}$ and $\hat J_x$ conserve the parity of the Cartesian mode occupation $n_x$. We therefore restrict the exact calculation to the even-$n_x$ Fock subspace and transform into the eigenbasis of $\hat J_x$, with eigenvalues $m_x$. In this basis, each dephasing half-step is a direct entrywise multiplication by
$e^{-\Lambda_B(m_x-m_x')^2\Delta t/2}$. In the effective model, $\hat J_x$ does not commute with $\hat H^{(0)}$, and we also work in the eigenbasis of $\hat J_x$.

\item \textbf{Channel C:}
In the effective model, $\hat J_z$ is diagonal in the standard $|J,m_z\rangle$ basis, so that each dephasing half-step reduces to an entrywise multiplication by $e^{-\Lambda_C(m_z-m_z')^2\Delta t/2}$. For the exact calculation, since $\hat J_z$ does not conserve the parity of $n_x$, we instead construct the Fock basis in the spherical modes $|n_+,n_0,n_-\rangle$, in which $\hat J_z=\hat n_+-\hat n_-$ is diagonal. We exploit the mirror symmetry $n_+\leftrightarrow n_-$, which commutes with $\hat H_{\mathrm{Exact}}$ and leaves the initial $+x$ coherent state invariant. Consequently, the density matrix remains block-diagonal with respect to mirror parity, with symmetric and antisymmetric blocks, $\hat\rho_{\mathrm{sym}}$ and $\hat\rho_{\mathrm{anti}}$, whose dimensions are approximately half the full Fock space dimension $\mathcal D=(N+1)(N+2)/2$. Each block evolves under its own diagonalized Hamiltonian propagator. The exact dephasing map couples the two blocks through closed-form factors depending on $m=n_+-n_-$ and involving both $(m-m')^2$ and $(m+m')^2$.
\end{itemize}

For noncommuting Hamiltonian and noise operators, the evolution is implemented using second-order Strang splitting, consisting of a dephasing half-step, an exact unitary step, and a second dephasing half-step. This applies to the exact calculations in all three channels and to the effective model calculations in channels B and C. The unitary propagators are obtained by diagonalizing the Hamiltonian in the corresponding noise-operator eigenbasis or symmetry-reduced basis. Numerical convergence with respect to the time step is checked by repeating selected calculations with a halved step size.

The basis construction, operator assembly, and dense eigendecompositions are performed on the CPU using NumPy and SciPy. Density-matrix propagation and the application of the dephasing maps are implemented in double precision on a GPU using JAX. Observable contractions are evaluated using NumPy or JAX, depending on the model and noise channel.

We calculate the collective-spin expectation values $\langle\hat{\mathbf J}\rangle$ and the symmetrized second moments to construct the covariance matrix
\begin{equation}
\mathcal C_{ab}=
\frac{1}{2}\langle\hat J_a\hat J_b+\hat J_b\hat J_a\rangle
-\langle\hat J_a\rangle\langle\hat J_b\rangle.
\end{equation}
The minimum eigenvalue of this matrix restricted to the plane perpendicular to $\langle\hat{\mathbf J}\rangle$ gives the minimum transverse variance $(\Delta\hat J_\perp)^2_{\min}$, from which we obtain the spin-squeezing parameter
\begin{equation}
\xi^2(t)=
\frac{2J\,(\Delta\hat J_\perp)^2_{\min}}{|\langle\hat{\mathbf J}\rangle|^2},
\end{equation}
with $J=N$, as in Sec.~\ref{sec:tact}. Observables are evaluated on regular output grids in the effective models and every five Strang steps in the exact calculations. Finally, the optimal squeezing parameters and corresponding times are extracted by fitting a local quadratic polynomial to $\ln\xi^2(t)$ around the sampled minimum.

Since storing dense density matrices scales as $\mathcal O(d_{\mathrm{red}}^2)$ with the symmetry-reduced Hilbert-space dimension $d_{\mathrm{red}}$, the exact open-system calculations are restricted to moderate atom numbers, with $N=40-120$ for each noise channel.

\end{document}